\pdfoutput=1
\documentclass[11pt,a4paper]{article}

\usepackage[T1]{fontenc}
\usepackage[utf8]{inputenc}
\usepackage{lmodern}
\usepackage{microtype}
\usepackage[margin=22mm]{geometry}
\usepackage{amsmath,amssymb,amsthm,mathtools}
\usepackage{booktabs,tabularx,array}
\usepackage{placeins}
\usepackage{graphicx}
\usepackage{xcolor}
\usepackage[authoryear,round]{natbib}
\usepackage[colorlinks=true,linkcolor=navy,citecolor=navy,urlcolor=navy]{hyperref}

\definecolor{navy}{HTML}{1B365D}
\definecolor{slate}{HTML}{2D3748}

\theoremstyle{plain}
\newtheorem{theorem}{Theorem}[section]

\newtheorem{proposition}{Proposition}[section]

\title{%
  \textbf{\Large Unified Time-Domain Matrix-Pencil Structure of Cell Death and Mutagenesis:}\\[3pt]
  \textbf{\large One-Target \texorpdfstring{$(n-1)$}{(n-1)}-th Root Collapse, Nonrepairable and Spontaneous Cell-Death Extensions, and Multi-Tier Dynamical Validation}%
}

\author{%
  Yuichiro Manabe$^{1,*}$, \quad Yoko Akiyama$^{1}$, \quad Fuminobu Sato$^{1}$\\[4pt]
  {\small $^{1}$Division of Sustainable Energy and Environmental Engineering, Graduate School of Engineering,}\\
  {\small The University of Osaka, 2-1 Yamadaoka, Suita, Osaka 565-0871, Japan}\\
  {\small $^{*}$Corresponding author: \texttt{manabe\_y@see.eng.osaka-u.ac.jp}}
}
\date{December 1, 2026\vspace{-8pt}}

\begin{document}
\maketitle

\begin{abstract}
Low-dose-rate cell killing in culture (the dynamic Elkind recovery model of Shibata et al.) and mutagenesis in vivo (the Whack-a-Mole [WAM] model) both reflect competition between radiation damage and biological repair or turnover. Extending \citet{manabe2026scaling}, we unify both tiers under one time-domain linear matrix pencil, $\frac{d\mathbf{x}}{dt} = (M_{\mathrm{bio}} + \gamma M_{\mathrm{rad}})\mathbf{x}$, via an augmented state vector without new free assumptions. First, comparing the dominant time-domain eigenvalue $|\omega_1(\gamma)|$ classifies three low-dose-rate asymptotics: tissue-turnover floor ($b_0 \propto \gamma^0$) in vivo, nonrepairable single-hit slope ($\alpha_s\gamma \propto \gamma^1$) in quiescent cells, and multi-target repair ($\propto \gamma^n$). Second, a Rayleigh--Ritz truncated steady-state bound sharpens the eigenvalue ceiling below $\alpha$, and we prove that the one-target $(n-1)$-th root $\widetilde{\Psi}_n(x) = (\mu_1/\alpha)^{1/(n-1)}$ ($x = \gamma/\gamma_{\mathrm{eff},*}$, $\gamma_{\mathrm{eff},*} = \gamma_*/n^{1/(n-1)}$) collapses uniformly onto the WAM curve $x/(1+x)$ for any $n\ge 2$ ($1.85\%$ max deviation at $n=5$). Third, adding nonrepairable single-hit killing $-\alpha_s I$ preserves $\widetilde{\Psi}_n$ invariance and fits quiescent mouse C3H 10T$_{1/2}$ survival across $55.6$--$0.06\ \mathrm{Gy/h}$ ($69$ points; $n=5$, $\log R_{\mathrm{adj}}^2 = 0.9672$), explaining the abrupt plateau below $0.29\ \mathrm{Gy/h}$. Fourth, incorporating direct spontaneous death ($\alpha_{s0}$) and endogenous sub-lethal damage ($\alpha_0$) shows how plating-efficiency normalization cancels $\alpha_{s0}$ identically while $\alpha_0$ produces a background dose-rate shift, superadditive cancellation breakdown, and a multi-target death floor across six primary datasets.
\end{abstract}


\section{Introduction}
\label{sec:intro}

In theoretical studies of cellular and tissue responses to low-dose-rate ionizing radiation, \citet{shibata2026dynamic} recently formulated a coupled ordinary differential equation (ODE) system incorporating first-order sub-lethal damage (SLD) recovery into classical multi-target single-hit theory, accurately reproducing the split-dose Chinese hamster V79 cell survival dataset of \citet{elkind1960radiation} ($D_1 = 5.05\ \mathrm{Gy},\ \tau = 0,\ 2.5,\ 23\ \mathrm{h}$) with only three fixed parameters ($n = 5,\ \alpha = 0.716\ \mathrm{Gy}^{-1},\ \beta = 0.3576\ \mathrm{h}^{-1}$) \citep{wada2025mathematical,shibata2026dynamic}. In parallel, for somatic and germline mutation frequencies in vivo, the Whack-a-Mole (WAM) model \citep{manabe2015whack,wada2016ddref,tsunoyama2019wam,bando2019wam,toki2026wam} captures the low-dose-rate saturation observed in the mega-mouse project \citep{russell1982mutation} and modern whole-genome sequencing (WGS) experiments.

Building on the split-dose formulation, \citet{manabe2026scaling} obtained closed-form dose-domain solutions for the Shibata model, identified a chromosome-arm target scale ($\approx 100\ \mathrm{Mbp}$) after correcting for redundant hits, predicted amplification of genome-size scaling from Sparrow's high-dose-rate law ($\propto G^1$; \citealp{sparrow1967chromosomes}) to $\propto G^n$ at low dose rates, showed how a single repair rate generates apparent biphasic recovery via logarithmic concavity, formulated the SSB-to-DSB hierarchy and cell-cycle redistribution constraints, and established determinant invariance and eigenvalue bounds for the dose-domain transition matrix. However, \citet{manabe2026scaling} focused primarily on dose-domain split-dose analysis of V79 cells, leaving three major questions open regarding continuous low-dose-rate exposures and the dynamical unification of cell death and mutagenesis:

\begin{enumerate}
  \item \textbf{Time-domain unification with the inhomogeneous WAM model:} Although \citet{manabe2026scaling} tabulated a qualitative correspondence between the steady-state WAM saturation ratio $d/(d+d_*)$ and the single-target damage fraction $q(\gamma)$, the inhomogeneous WAM ODE with constant spontaneous mutation inflow and the homogeneous Shibata ODE had not been placed within a single time-evolution equation to compare their per-unit-time relaxation rates in the low-dose-rate limit ($\gamma \to 0$): tissue turnover floor ($\propto \gamma^0$), nonrepairable single-hit cell death ($\propto \gamma^1$), and pure multi-target repair ($\propto \gamma^n$).
  \item \textbf{Target-number scaling collapse onto a universal curve and bound sharpening:} In the unscaled coordinates of \citet{manabe2026scaling}, the low-dose-rate slope of the dimensionless survival gradient scales as $n-1$, causing cell-death curves for $n=2,3,5$ to diverge from the WAM curve (slope $1$). It remained unproven whether rescaling via the $(n-1)$-th root---bringing multi-target lethality onto a ``per-target'' basis---yields uniform convergence to the universal WAM curve $x/(1+x)$ for arbitrary $n\ge 2$, and whether the prior eigenvalue upper bound (which overestimates the high-dose-rate limit $\alpha$ by a factor of $n$) can be sharpened below $\alpha$ across all dose rates.
  \item \textbf{Validation on continuous low-dose-rate survival data and formulation of spontaneous cell death:} Continuous low-dose-rate survival experiments had not yet been analyzed within this framework. In particular, \citet{wells1983doserate} observed in contact-inhibited plateau-phase mouse C3H 10T$_{1/2}$ cells that prominent dose-rate sparing down to $0.49\ \mathrm{Gy/h}$ disappears abruptly below $\gamma \le 0.29\ \mathrm{Gy/h}$, collapsing onto a shared single-exponential plateau ($D_0 \approx 7.32\ \mathrm{Gy}$). Furthermore, to bridge high-dose-rate data toward ultra-low dose rates and in vivo tissues, it is necessary to distinguish direct spontaneous death (cancelled by plating-efficiency normalization) from endogenous SLD (which competes with radiation repair via noncommutativity) and quantify both pathways from primary experimental datasets.
\end{enumerate}

In this paper, building directly upon \citet{manabe2026scaling}, we address these three questions using published parameter calibrations and open primary experimental data alone (quantitative inter-species extrapolation from mouse parameters to specific human risk projections is left as a future step built upon this mathematical framework). For clarity of exposition, all new theorems and propositions are stated in the main text (Sections~\ref{sec:spectrum} and \ref{sec:spontaneous_full}), while complete proofs, cancellation-free numerical algorithms for ultra-low dose rates, and literature conversion procedures are collected in Appendices~\ref{app:notation}--\ref{app:params}.

\section{Unified Time-Domain Matrix Pencil for Cell Death and WAM Mutagenesis}
\label{sec:framework}

\subsection{Augmented State-Vector Time-Domain Linear Matrix Pencil}

To prevent unit ambiguity, we standardize time in $\mathrm{h}$, absorbed dose in $\mathrm{Gy}$, and dose rate in $\gamma\ [\mathrm{Gy/h}]$, noting the conversion $\mathrm{mGy/day} = 24{,}000\,\gamma\ [\mathrm{Gy/h}]$ for chronic animal studies. Any linear dynamical system under constant dose rate $\gamma \ge 0$---even an inhomogeneous one containing constant source terms---can be written in homogeneous form by appending a constant basis entry $1$ to form an augmented state vector $\mathbf{x}(t)$ (Appendix~\ref{app:notation}). Separating radiation-independent biological processes $M_{\mathrm{bio}}\ [\mathrm{h}^{-1}]$ (repair, tissue turnover) from radiation-driven processes $M_{\mathrm{rad}}\ [\mathrm{Gy}^{-1}]$ produces a single first-order linear matrix pencil:
\begin{equation}
\frac{d\mathbf{x}}{dt} = \bigl(M_{\mathrm{bio}} + \gamma M_{\mathrm{rad}}\bigr)\mathbf{x},
\qquad \text{or equivalently for total dose } D = \gamma t:\quad
\frac{d\mathbf{x}}{dD} = \left(M_{\mathrm{rad}} + \frac{1}{\gamma}M_{\mathrm{bio}}\right)\mathbf{x}.
\label{eq:unified_pencil}
\end{equation}
Equation~\eqref{eq:unified_pencil} defines three fundamental quantities across all tiers: (i) the \textbf{dominant time-domain eigenvalue} $\omega_1(\gamma)\ [\mathrm{h}^{-1}]$ (the slowest nontrivial decay mode excluding any conserved zero eigenvalue), giving the relaxation rate per unit time; (ii) the \textbf{minimal dose-domain eigenvalue} $\lambda_1(\gamma) = -\omega_1(\gamma)/\gamma\ [\mathrm{Gy}^{-1}]$, giving the terminal exponential slope per unit dose; and (iii) the \textbf{characteristic dose rate} $\gamma_*\ [\mathrm{Gy/h}]$ where biological repair/clearance balances radiation damage induction.

\subsection{Operator Correspondence Between the Shibata Cell-Death Model and Inhomogeneous WAM Model}

In the multi-target cell-death model of \citet{shibata2026dynamic}, let $\mathbf{p}(t) = (p^{(0)}(t),\dots,p^{(n-1)}(t))^T$ denote the probability vector of surviving cells carrying $i \in \{0,1,\dots,n-1\}$ damaged out of $n$ independent targets, with per-target damage rate $\alpha\ [\mathrm{Gy}^{-1}]$, repair rate $\beta\ [\mathrm{h}^{-1}]$, and nonrepairable single-hit lethal rate $\alpha_s \ge 0\ [\mathrm{Gy}^{-1}]$ introduced below. Its time evolution takes the form of Eq.~\eqref{eq:unified_pencil} (\citealp{shibata2026dynamic,manabe2026scaling}; definitions of $F$ and $R$ are given in Eq.~\eqref{eq:FR_def}):
\begin{equation}
\frac{d\mathbf{p}}{dt} = \Bigl(\underbrace{-\beta R}_{M_{\mathrm{bio}}^{\mathrm{cell}}} + \gamma\underbrace{(-\alpha F - \alpha_s I)}_{M_{\mathrm{rad}}^{\mathrm{cell}}}\Bigr)\mathbf{p}, \qquad
\gamma_* \equiv \frac{\beta}{\alpha}\ [\mathrm{Gy/h}], \qquad
S(t) = \sum_{i=0}^{n-1} p^{(i)}(t).
\label{eq:cell_pencil}
\end{equation}
For the split-dose V79 experiment \citep{elkind1960radiation} ($D_1 = 5.05\ \mathrm{Gy},\ \tau = 0,\ 2.5,\ 23\ \mathrm{h}$), \citet{shibata2026dynamic} and \citet{manabe2026scaling} established $n = 5,\ \alpha = 0.716\ \mathrm{Gy}^{-1},\ \beta = 0.3576\ \mathrm{h}^{-1}$ ($\gamma_* = 0.4994\ \mathrm{Gy/h}$) with closed-form reproduction $R_{\mathrm{adj}}^2 = 0.9858$.

In the WAM model \citep{manabe2015whack,wada2016ddref,tsunoyama2019wam,bando2019wam,toki2026wam}, somatic stem-cell mutation frequency $m(t)$ obeys the inhomogeneous ODE
\begin{equation}
\frac{dm}{dt} = (a_0 + a_1\gamma) - (b_0 + b_1\gamma)\,m,
\label{eq:wam_ode}
\end{equation}
where $a_0\ [\mathrm{h}^{-1}]$ is the spontaneous mutation rate, $a_1\gamma\ [\mathrm{h}^{-1}]$ the radiation-induced mutation rate, $b_0\ [\mathrm{h}^{-1}]$ the spontaneous turnover/elimination rate, and $b_1\gamma\ [\mathrm{h}^{-1}]$ the radiation-induced elimination rate of mutated cells. Appending a constant basis coordinate $1$ yields $\mathbf{x}(t) = (m(t), 1)^T$, embedding Eq.~\eqref{eq:wam_ode} directly into the homogeneous pencil~\eqref{eq:unified_pencil}:
\begin{equation}
\frac{d}{dt}\begin{pmatrix} m \\ 1 \end{pmatrix}
= \left[
\underbrace{\begin{pmatrix} -b_0 & a_0 \\ 0 & 0 \end{pmatrix}}_{M_{\mathrm{bio}}^{\mathrm{WAM}}}
+ \gamma
\underbrace{\begin{pmatrix} -b_1 & a_1 \\ 0 & 0 \end{pmatrix}}_{M_{\mathrm{rad}}^{\mathrm{WAM}}}
\right]
\begin{pmatrix} m \\ 1 \end{pmatrix}.
\label{eq:wam_pencil}
\end{equation}
Its nontrivial eigenvalue is $\omega_{\mathrm{WAM}}(\gamma) = -(b_0 + b_1\gamma)$. Defining the critical dose rate $d_* \equiv b_0/b_1\ [\mathrm{Gy/h}]$ and dimensionless dose rate $\tilde{\gamma} \equiv \gamma/d_*$, the excess equilibrium mutation fraction normalized by saturation $m_\infty(\gamma) = (a_0+a_1\gamma)/(b_0+b_1\gamma)$ follows a single curve:
\begin{equation}
\Phi_{\mathrm{WAM}}(\tilde{\gamma}) \equiv \frac{m_\infty(\gamma)-m_\infty(0)}{m_\infty(\infty)-m_\infty(0)} = \frac{\tilde{\gamma}}{1+\tilde{\gamma}}.
\label{eq:wam_phi}
\end{equation}
Table~\ref{tab:death_wam_iso} summarizes the structural correspondence between both models under the unified matrix pencil (including the spontaneous death extension $(\alpha_{s0}, \alpha_0)$ formulated in Section~\ref{sec:spontaneous_full}).

\begin{table}[tbp]
\centering
\caption{Structural correspondence between the full dynamic cell-death model and the augmented inhomogeneous WAM model under the time-domain linear matrix pencil.}
\label{tab:death_wam_iso}
\footnotesize
\renewcommand{\arraystretch}{1.28}
\begin{tabularx}{\textwidth}{@{}>{\raggedright\arraybackslash}p{3.5cm}>{\raggedright\arraybackslash}p{5.5cm}>{\raggedright\arraybackslash}X@{}}
\toprule
Role / Property & Cell Death: Full Shibata Model (V79 / C3H 10T$_{1/2}$ / Human) & Mutagenesis: Augmented WAM Model (In Vivo Mouse) \\
\midrule
State vector $\mathbf{x}(t)$ &
$\mathbf{p}(t) = (p^{(0)},\dots,p^{(n-1)})^T$ (survival probabilities) &
$(m(t),\ 1)^T$ (mutation frequency + constant basis) \\
Biological operator $M_{\mathrm{bio}}\ [\mathrm{h}^{-1}]$ &
$-\bigl(\beta R + \alpha_0 F + \alpha_{s0} I\bigr)$ (SLD repair + endogenous SLD + direct death) &
$\begin{pmatrix}-b_0 & a_0 \\ 0 & 0\end{pmatrix}$ (tissue turnover \& spontaneous mutation) \\
Radiation operator $M_{\mathrm{rad}}\ [\mathrm{Gy}^{-1}]$ &
$-\bigl(\alpha F + \alpha_s I\bigr)$ (multi-target hits + nonrepairable 1-hit) &
$\begin{pmatrix}-b_1 & a_1 \\ 0 & 0\end{pmatrix}$ (mutation induction \& competitive clearance) \\
Biological time constant $\tau_{\mathrm{bio}}\ [\mathrm{h}]$ &
$1/\beta = 2.80\ \mathrm{h}$ (V79), $5.30\ \mathrm{h}$ (C3H); $1/\alpha_{s0}$ spontaneous/turnover lifetime &
$1/b_0 = 312.5\text{--}333.3\ \mathrm{h}$ ($13.0$--$13.9\ \mathrm{days}$; tissue turnover) \\
Characteristic / equivalent dose rates &
$\gamma_* = \beta/\alpha$, $\gamma_0 = \alpha_0/\alpha$, $\gamma_{s0} = \alpha_{s0}/\alpha_s$, $d_*^{\mathrm{cell}} = \omega_0^{\mathrm{cell}}/\alpha_{\mathrm{eff}}$ &
$d_* = b_0/b_1 = 0.0221\text{--}0.0320\ \mathrm{Gy/h}$, $d_a = a_0/a_1 = 1.07\text{--}1.10\ \mathrm{mGy/h}$ \\
Low-dose-rate asymptotics of $|\omega_1(\gamma)|$ &
$\alpha_{s0}+\alpha_s\gamma+(\gamma+\gamma_0)\mu_1(\gamma+\gamma_0)$ ($\omega_0^{\mathrm{cell}}\propto\gamma^0$ unnormalized; $\alpha_s\gamma\propto\gamma^1$ or $\propto\gamma^n$ under PE norm.) &
$b_0 + b_1\gamma$ (turnover plateau $b_0 \propto\gamma^0$ for $\gamma\ll d_*$) \\
One-target collapse onto universal curve &
$\widetilde{\Psi}_n(x+x_0) = \bigl(\frac{\mu_1(\gamma+\gamma_0)}{\alpha}\bigr)^{\frac{1}{n-1}} \to \frac{x+x_0}{1+x+x_0}$ ($1.85\%$ max diff. at $n=5$) &
$\Phi_{\mathrm{WAM}}(\tilde{\gamma}) = \frac{\tilde{\gamma}}{1+\tilde{\gamma}}$ (exact single curve) \\
\bottomrule
\end{tabularx}
\end{table}

\subsection{Direct Comparison on the Absorbed-Dose Axis: Mega-Mouse WAM vs.\ V79 Data}

\begin{figure}[tbp]
\centering
\includegraphics[width=0.98\textwidth]{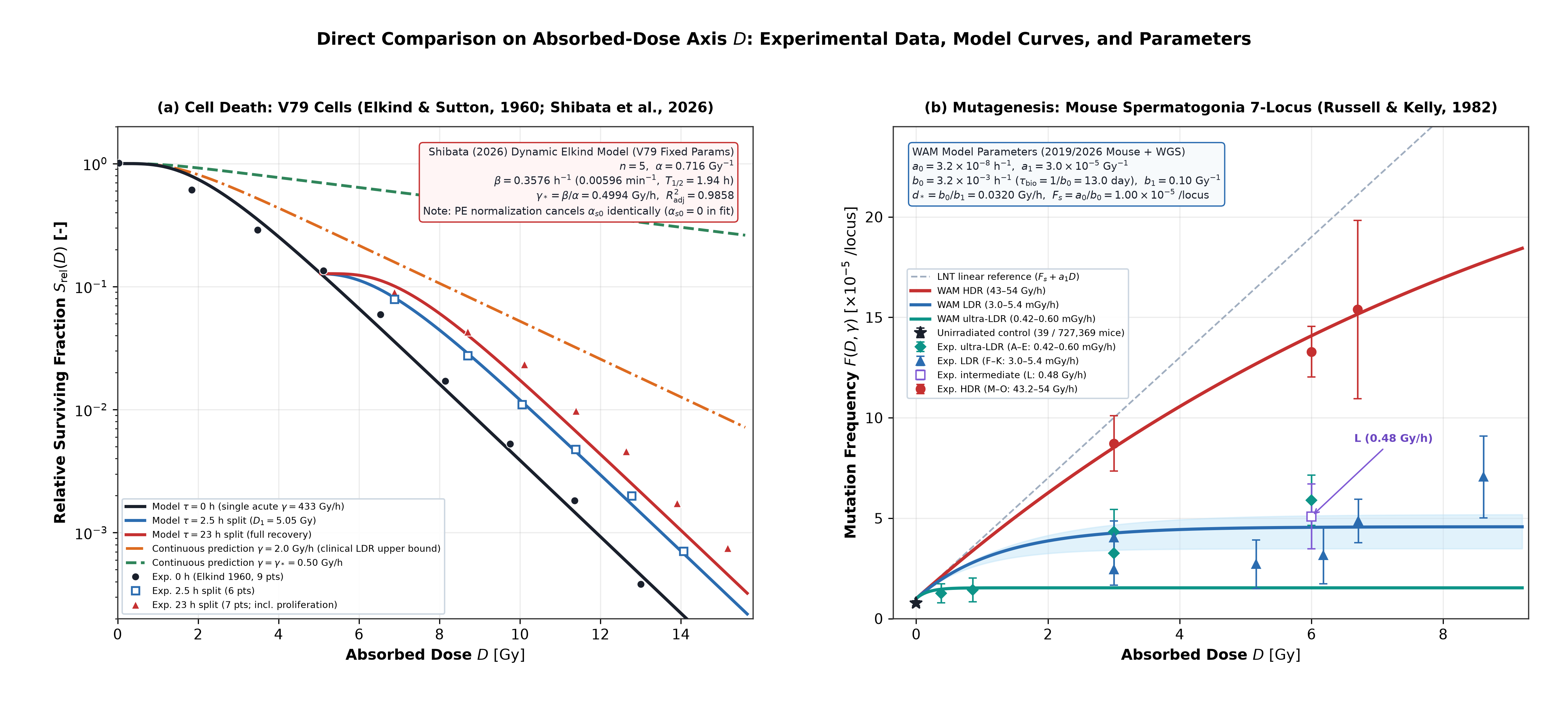}
\caption{Direct comparison of experimental data and baseline models on the absorbed-dose axis $D\ [\mathrm{Gy}]$. (a) Split-dose V79 cell survival ($22$ points; \citealp{elkind1960radiation,shibata2026dynamic}, $R_{\mathrm{adj}}^2=0.9858$) and parameter-free continuous-exposure predictions ($\gamma=2.0,\ 0.50\ \mathrm{Gy/h}$). (b) Mouse spermatogonia 7-locus mutation frequencies across $15$ dose-rate groups (\citealp{russell1982mutation,manabe2013comparison}; control $39/727{,}369$ mice, Poisson $1\sigma$ bars) fitted by the WAM model (\citealp{bando2019wam,toki2026wam}; $d_*=0.0320\ \mathrm{Gy/h}$).}
\label{fig:dose_response}
\end{figure}

Before analyzing eigenvalue spectra, Fig.~\ref{fig:dose_response} directly illustrates how the baseline parameter sets reproduce experimental observations on the absorbed-dose axis $D\ [\mathrm{Gy}]$. Figure~\ref{fig:dose_response}(a) shows the $22$ split-dose V79 survival points of \citet{elkind1960radiation} ($n=5,\ \alpha=0.716\ \mathrm{Gy}^{-1},\ \beta=0.3576\ \mathrm{h}^{-1},\ \gamma_*=0.4994\ \mathrm{Gy/h},\ R_{\mathrm{adj}}^2=0.9858$) alongside parameter-free continuous-irradiation predictions at the upper clinical brachytherapy limit ($\gamma=2.0\ \mathrm{Gy/h}$, \citealp{icru1985report38}) and at $\gamma = \gamma_* = 0.50\ \mathrm{Gy/h}$.

Figure~\ref{fig:dose_response}(b) displays the 2019/2026 integrated mega-mouse and WGS WAM fit \citep{bando2019wam,toki2026wam} to the $15$ irradiated groups (A--O) and unirradiated control ($39/727{,}369$ offspring) of the Russell and Kelly (1982) mouse spermatogonia 7-locus dataset (tabulated in \citealp{manabe2013comparison} Table~1), using $a_0=3.2\times 10^{-8}\ \mathrm{h}^{-1},\ a_1=3.0\times 10^{-5}\ \mathrm{Gy}^{-1},\ b_0=3.2\times 10^{-3}\ \mathrm{h}^{-1}\ (\tau_{\mathrm{bio}}=312.5\ \mathrm{h}\approx 13.0\ \mathrm{days}),\ b_1=0.10\ \mathrm{Gy}^{-1},\ d_*=0.0320\ \mathrm{Gy/h}=32.0\ \mathrm{mGy/h}=768\ \mathrm{mGy/day}$. Comparison with the earlier mega-mouse-only WAM fit of \citet{wada2016ddref} (Table~1: $a_0=3.24\times 10^{-8}\ \mathrm{h}^{-1},\ a_1=2.94\times 10^{-5}\ \mathrm{Gy}^{-1},\ b_0=3.00\times 10^{-3}\ \mathrm{h}^{-1}\ [\tau_{\mathrm{bio}}=333.3\ \mathrm{h}\approx 13.9\ \mathrm{days}],\ b_1=0.136\ \mathrm{Gy}^{-1},\ d_*=0.0221\ \mathrm{Gy/h}=22.1\ \mathrm{mGy/h}=529\ \mathrm{mGy/day},\ d_a=1.10\ \mathrm{mGy/h}$) confirms that $b_0$, $b_1$, and $d_a$ remain consistent across dataset updates.

\section{Sharpened Variational Bound, One-Target \texorpdfstring{$(n-1)$}{(n-1)}-th Root Collapse, and Nonrepairable Extension}
\label{sec:spectrum}

\subsection{Summary of Prior Spectral Results, Uniform Collapse Theorem, and \texorpdfstring{$\alpha_s$}{alpha\_s} Proposition}

For the reversible damage-repair matrix $A(b)\equiv \alpha F + b R$ ($b\equiv\beta/\gamma$) in Eq.~\eqref{eq:cell_pencil}, \citet{manabe2026scaling} (Theorems~A.1 and B.1) proved three foundational properties: (1) for every $n\ge 2$ and $\gamma>0$, a diagonal similarity transform $W A(b) W^{-1}$ reduces $A(b)$ to an irreducible real symmetric tridiagonal matrix $A_{\mathrm{sym}}(b)$ with simple positive eigenvalues $0<\mu_1(\gamma)<\mu_2(\gamma)<\dots<\mu_n(\gamma)$; (2) the determinant invariance $\det A(b)=\prod_{k=1}^n\mu_k(\gamma)=n!\alpha^n$ holds identically (enabling cancellation-free computation of $\mu_1$ at ultra-low dose rates via Eq.~\eqref{eq:mu1_det_trick} in Appendix~\ref{app:notation}); and (3) Cauchy eigenvalue interlacing gives the two-sided bound
\begin{equation}
\alpha\,q(\gamma)^{n-1} < \mu_1(\gamma) < n\alpha\,q(\gamma)^{n-1}
\qquad \left(q(\gamma) \equiv \frac{\gamma}{\gamma + \gamma_*}\right),
\label{eq:paper1_bounds}
\end{equation}
so that $\Psi_n(\tilde{\gamma})\equiv\mu_1(\gamma)/\alpha$ ($\tilde{\gamma}=\gamma/\gamma_*$) approaches $1$ for $\tilde{\gamma}\gg 1$ and $n\tilde{\gamma}^{n-1}$ for $\tilde{\gamma}\ll 1$.

Two mathematical issues remained. First, the upper bound $n\alpha q^{n-1}$ in Eq.~\eqref{eq:paper1_bounds} grows to $n\alpha$ at high dose rates ($\gamma\gtrsim\gamma_*$), overestimating the true bound $\mu_1 < \alpha$ by a factor of $n$. Second, because $\Psi_n(\tilde{\gamma})$ scales with slope $n-1$ at low dose rates, it diverges from the slope-$1$ WAM curve unless converted to a per-target basis via an $(n-1)$-th root with uniform error control across all dose rates. Theorem~\ref{thm:one_target_collapse} resolves both issues simultaneously (proof in Appendix~\ref{app:proofs}).

\begin{theorem}[Rayleigh--Ritz Bound Sharpening and One-Target $(n-1)$-th Root Uniform Collapse]
\label{thm:one_target_collapse}
Fix $n \ge 2$, $\alpha > 0$, and $\beta > 0$. Then for every dose rate $\gamma > 0$:
\begin{enumerate}
  \item \textbf{Variational upper bound:} Evaluating the Rayleigh quotient of the truncated steady-state eigenvector $\tilde{\mathbf{z}}$ of the non-absorbing symmetrized generator $\bar{A}_{\mathrm{sym}}$ on surviving states $\{0,\dots,n-1\}$ yields the strict inequality improving Eq.~\eqref{eq:paper1_bounds} at all dose rates:
  \begin{equation}
  \alpha\,q(\gamma)^{n-1} < \mu_1(\gamma) < \frac{n\alpha\,q(\gamma)^{n-1}}{\sum_{k=0}^{n-1} q(\gamma)^k} < \alpha,
  \label{eq:rr_upper_bound}
  \end{equation}
  matching both asymptotes $\mu_1 \sim n\alpha q^{n-1}$ ($\gamma\to 0$) and $\mu_1 \to \alpha$ ($\gamma\to\infty$) exactly.
  \item \textbf{Uniform collapse via $(n-1)$-th root:} The single-target steady fraction obeys $q(\tilde{\gamma}) = \tilde{\gamma}/(1+\tilde{\gamma}) = \Phi_{\mathrm{WAM}}(\tilde{\gamma})$ identically. Defining the scaling factor $c_n \equiv n^{1/(n-1)} \in (1, 2]$, effective characteristic dose rate $\gamma_{\mathrm{eff},*} \equiv \gamma_*/c_n$, effective dimensionless dose rate $x \equiv \gamma/\gamma_{\mathrm{eff},*} = c_n\tilde{\gamma}$, and scaled root response $\widetilde{\Psi}_n(x) \equiv \bigl(\mu_1(\gamma)/\alpha\bigr)^{1/(n-1)}$, we have the strict envelope for all $x > 0$:
  \begin{equation}
  \frac{x}{c_n + x} < \widetilde{\Psi}_n(x) < \min\!\left(1,\; \frac{x}{1 + c_n^{-1}x}\right),
  \label{eq:collapse_envelope}
  \end{equation}
  and the uniform error bound relative to the universal WAM curve $\Phi_{\mathrm{WAM}}(x) = x/(1+x)$:
  \begin{equation}
  \sup_{x > 0}\left|\widetilde{\Psi}_n(x) - \frac{x}{1+x}\right| \le \frac{c_n - 1}{2c_n - 1} \xrightarrow[n\to\infty]{} 0,
  \label{eq:uniform_collapse_bound}
  \end{equation}
  with exact asymptotic agreement $\widetilde{\Psi}_n(x) = x + O(x^2)$ for $x\ll 1$ and $\widetilde{\Psi}_n(x) \to 1$ for $x\gg 1$.
\end{enumerate}
\end{theorem}

\begin{figure}[tbp]
\centering
\includegraphics[width=0.98\textwidth]{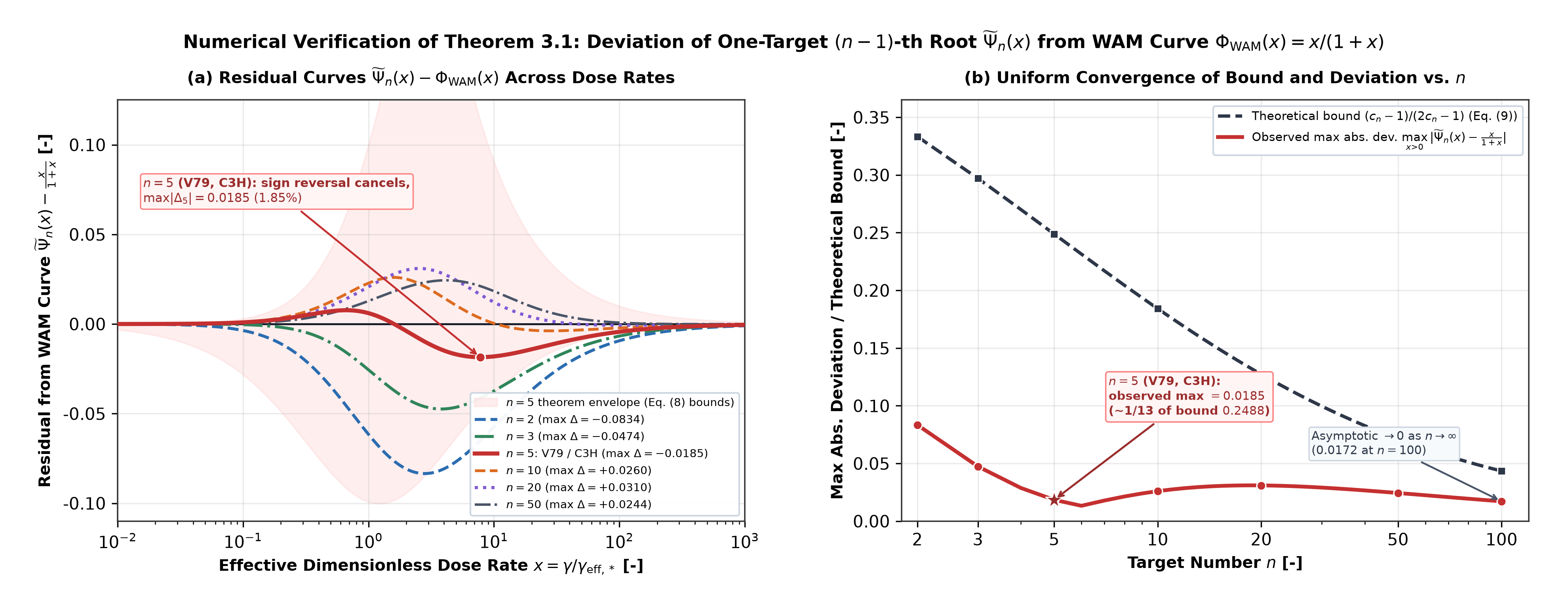}
\caption{Numerical verification of Theorem~\ref{thm:one_target_collapse}. (a) Residuals $\Delta_n(x) = \widetilde{\Psi}_n(x) - x/(1+x)$ versus $x = \gamma/\gamma_{\mathrm{eff},*}$ and the $n=5$ theorem envelope (Eq.~\eqref{eq:collapse_envelope}); sign cancellation limits the $n=5$ deviation to $0.0185$ ($1.85\%$). (b) Uniform convergence of the theoretical bound $(c_n-1)/(2c_n-1)$ and observed maximum deviation across $n\in[2, 100]$.}
\label{fig:thm31_validation}
\end{figure}

Numerical verification across $n\in[2,100]$ and $x\in[10^{-4}, 10^4]$ ($\tilde{\gamma}\in[10^{-5}, 10^5]$) confirms that Eqs.~\eqref{eq:rr_upper_bound} and \eqref{eq:collapse_envelope} hold strictly throughout. As summarized in Table~\ref{tab:thm31_validation} and Fig.~\ref{fig:thm31_validation}, observed maximum deviations $\max_{x>0}|\widetilde{\Psi}_n(x)-x/(1+x)|$ are much smaller than the worst-case bound $(c_n-1)/(2c_n-1)$. In particular, for \textbf{$n=5$ (V79 and C3H 10T$_{1/2}$ cells; $\gamma_{\mathrm{eff},*} = 0.4994/5^{1/4} = 0.3340\ \mathrm{Gy/h}$), opposite-signed residuals nearly cancel, yielding a maximum deviation of only $0.0185$ ($1.85\%$)}---roughly $1/13$ of the theoretical bound $0.2488$---before rising slightly at $n=10, 20$ ($0.0260,\ 0.0310$) and decaying monotonically toward $0$ as $n\to\infty$ (Fig.~\ref{fig:thm31_validation}(b)).

\begin{table}[tbp]
\centering
\caption{Numerical verification of Theorem~\ref{thm:one_target_collapse}: scaling factor $c_n$, theoretical uniform bound, and observed maximum absolute deviation from the universal WAM curve ($x\in[10^{-4}, 10^4]$).}
\label{tab:thm31_validation}
\footnotesize
\renewcommand{\arraystretch}{1.18}
\begin{tabularx}{\textwidth}{@{}l*{5}{>{\centering\arraybackslash}X}@{}}
\toprule
Target count $n$ & Scaling factor\newline $c_n=n^{\frac{1}{n-1}}$ & Theoretical bound\newline $\frac{c_n-1}{2c_n-1}$ & Observed max dev.\newline $\max_x|\Delta_n(x)|$ & Peak location\newline $x_{\max}$ & Signed residual\newline $\Delta_n(x_{\max})$ \\
\midrule
$2$ & $2.0000$ & $0.3333$ & $0.0834\ (8.34\%)$ & $2.80$ & $-0.0834$ \\
$3$ & $1.7321$ & $0.2971$ & $0.0474\ (4.74\%)$ & $3.80$ & $-0.0474$ \\
\textbf{$5$ (V79, C3H)} & $\mathbf{1.4953}$ & $\mathbf{0.2488}$ & $\mathbf{0.0185\ (1.85\%)}$ & $\mathbf{7.76}$ & $\mathbf{-0.0185}$ \\
$10$ & $1.2915$ & $0.1842$ & $0.0260\ (2.60\%)$ & $1.58$ & $+0.0260$ \\
$20$ & $1.1708$ & $0.1273$ & $0.0310\ (3.10\%)$ & $2.55$ & $+0.0310$ \\
$50$ & $1.0831$ & $0.0713$ & $0.0244\ (2.44\%)$ & $4.17$ & $+0.0244$ \\
$100$ & $1.0476$ & $0.0435$ & $0.0172\ (1.72\%)$ & $5.54$ & $+0.0172$ \\
\bottomrule
\end{tabularx}
\end{table}

Next, whereas \citet{manabe2026scaling} briefly noted a nonrepairable single-hit lethal term $-\alpha_s I$ at high dose rates, Proposition~\ref{prop:nonrepairable_shift} characterizes its exact role in the time domain, one-target scaling, and low-dose-rate plateau transitions (proof in Appendix~\ref{app:proofs}).

\begin{proposition}[Invariance and Low-Dose-Rate Plateau Transition Under Nonrepairable Single-Hit Killing]
\label{prop:nonrepairable_shift}
For the two-component matrix pencil~\eqref{eq:cell_pencil} with nonrepairable single-hit rate $\alpha_s \ge 0\ [\mathrm{Gy}^{-1}]$, commutativity with the identity matrix $I$ yields:
\begin{enumerate}
  \item \textbf{Factorization and spectral shift:} $S(D,\gamma) = e^{-\alpha_s D}\,S_{\mathrm{Shibata}}(D,\gamma;n,\alpha,\beta)$, minimal dose-domain eigenvalue $\lambda_1(\gamma) = \alpha_s + \mu_1(\gamma)$, and dominant time-domain eigenvalue $|\omega_1(\gamma)| = \gamma\bigl(\alpha_s + \mu_1(\gamma)\bigr)$.
  \item \textbf{Exact invariance of one-target collapse:} The repairable excess slope $(\lambda_1(\gamma)-\alpha_s)/\alpha = \mu_1(\gamma)/\alpha$ and its $(n-1)$-th root $\widetilde{\Psi}_n(x)$ obey the identical envelope and universal curve of Theorem~\ref{thm:one_target_collapse}, independent of $\alpha_s$.
  \item \textbf{Abrupt plateau transition:} Below $\gamma_{\mathrm{eff},*}$, Theorem~\ref{thm:one_target_collapse} ensures $\mu_1(\gamma) < \alpha(\gamma/\gamma_{\mathrm{eff},*})^{n-1}$, so the repairable multi-target term collapses as $\gamma^{n-1}$. Once $\gamma$ falls below the crossover $\mu_1(\gamma_{\mathrm{plat}}) = \alpha_s$, dose-rate sparing vanishes rapidly and the terminal slope flattens onto $\lambda_1 \to \alpha_s$ ($D_0 \to 1/\alpha_s$).
\end{enumerate}
\end{proposition}

\subsection{Visualization of Three Time-Domain Asymptotics and Universal Collapse}

\begin{figure}[tbp]
\centering
\includegraphics[width=0.98\textwidth,height=0.72\textheight,keepaspectratio]{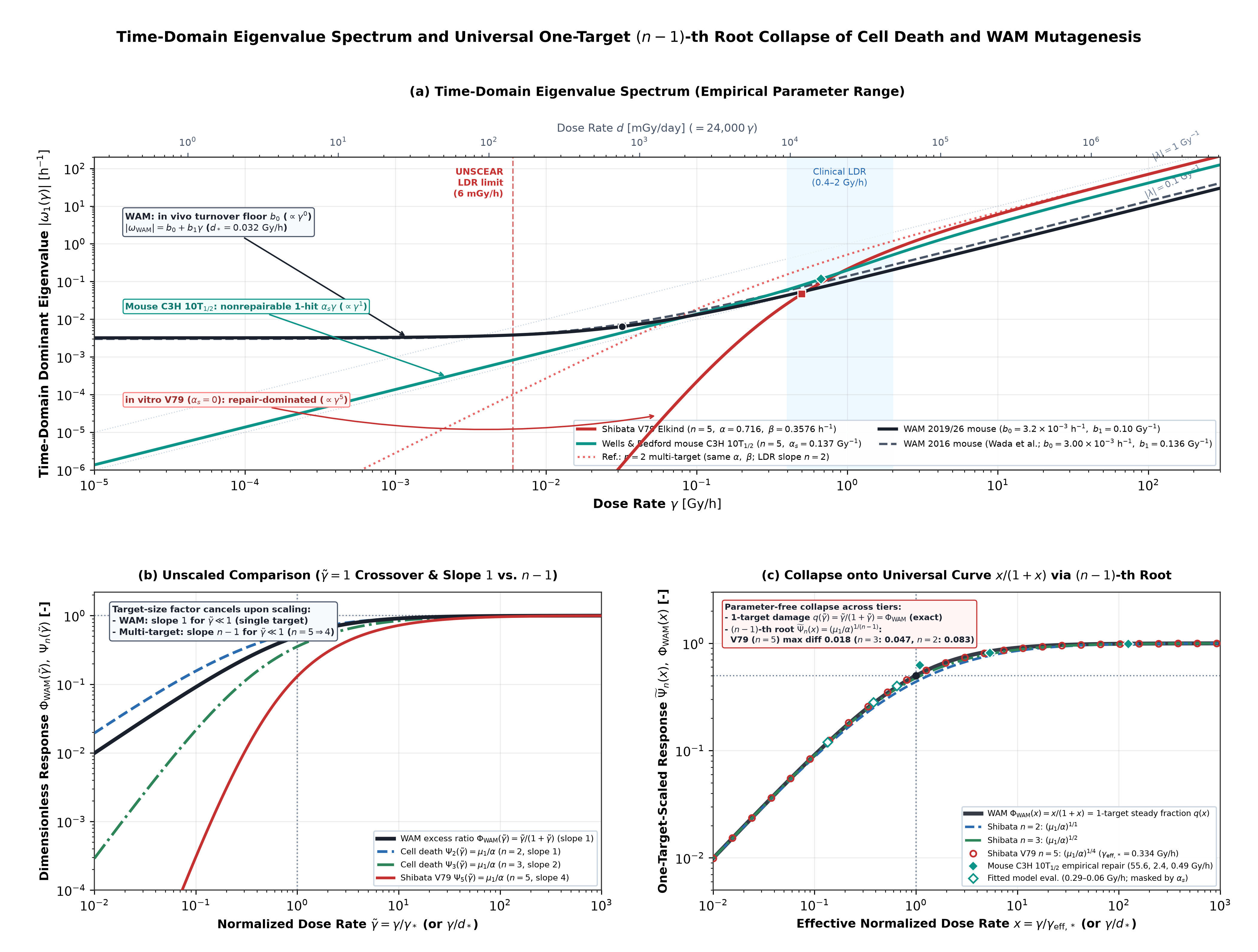}
\caption{Time-domain eigenvalue spectrum and one-target $(n-1)$-th root collapse onto the universal WAM curve. (a) Dominant time-domain eigenvalue $|\omega_1(\gamma)|\ [\mathrm{h}^{-1}]$: cell death (V79, mouse C3H 10T$_{1/2}$) and WAM mutagenesis (2019/2026 and \citealp{wada2016ddref}) converge to $|\lambda| = 0.1$--$1\ \mathrm{Gy}^{-1}$ at high dose rates, whereas low dose rates split into three asymptotics: tissue-turnover floor $\propto\gamma^0$ (WAM), nonrepairable single-hit slope $\propto\gamma^1$ (C3H 10T$_{1/2}$), and pure multi-target repair $\propto\gamma^5$ (V79). (b) Unscaled comparison $\Psi_n(\tilde{\gamma})$ vs.\ $\Phi_{\mathrm{WAM}}(\tilde{\gamma})$ showing slope $1$ vs.\ $n-1$. (c) One-target $(n-1)$-th root collapse $\widetilde{\Psi}_n(x)$ from Theorem~\ref{thm:one_target_collapse}: V79 ($n=5$, max diff.\ $0.0185$) and the repairable component of C3H 10T$_{1/2}$ (filled teal diamonds: three empirical resolvable dose rates $55.6, 2.4, 0.49\ \mathrm{Gy/h}$; hollow diamonds: three fitted-model evaluations $0.29$--$0.06\ \mathrm{Gy/h}$ buried in the $\alpha_s$ floor) collapse onto $x/(1+x)$.}
\label{fig:spectrum}
\end{figure}

Figure~\ref{fig:spectrum}(a) plots the dominant time-domain eigenvalue $|\omega_1(\gamma)|\ [\mathrm{h}^{-1}]$ obtained solely from published empirical parameters via Eqs.~\eqref{eq:unified_pencil}, \eqref{eq:cell_pencil}, and \eqref{eq:wam_pencil}. At high dose rates ($\gamma \gtrsim 0.5\ \mathrm{Gy/h}$), cultured cell killing (V79 $\alpha = 0.716\ \mathrm{Gy}^{-1}$, C3H 10T$_{1/2}$ $\alpha+\alpha_s = 0.419\ \mathrm{Gy}^{-1}$) and WAM mutated-cell clearance ($b_1 = 0.10\ \mathrm{Gy}^{-1}$ in \citealp{bando2019wam,toki2026wam}; $b_1 = 0.136\ \mathrm{Gy}^{-1}$ in \citealp{wada2016ddref}) cluster within $|\lambda| = 0.1$--$1\ \mathrm{Gy}^{-1}$. By contrast, at low dose rates ($\gamma \ll \gamma_*$), three asymptotic power laws emerge:
\begin{enumerate}
  \item \textbf{In vivo WAM model ($\propto\gamma^0$ horizontal floor):} Physiological tissue turnover $b_0$ persists without irradiation, clamping $|\omega_{\mathrm{WAM}}|\to b_0$.
  \item \textbf{Cultured cells with nonrepairable single-hit lethality ($\propto\gamma^1$):} By Proposition~\ref{prop:nonrepairable_shift}, $\alpha_s\gamma$ overtakes the multi-target term $\gamma\mu_1(\gamma)\propto\gamma^n$, giving $|\omega_1|\sim\alpha_s\gamma$.
  \item \textbf{Pure multi-target repair ($\propto\gamma^n,\ n=5$):} In V79 ($\alpha_{s0}=0,\ \alpha_s=0$), simultaneous target repair suppresses lethality as $|\omega_1|\sim n\alpha\gamma_*^{1-n}\gamma^n$.
\end{enumerate}

The contrast between Fig.~\ref{fig:spectrum}(b) and Fig.~\ref{fig:spectrum}(c) highlights the significance of Theorem~\ref{thm:one_target_collapse}. In the unscaled coordinates of \citet{manabe2026scaling} (Fig.~\ref{fig:spectrum}(b)), cell-death curves branch apart by target number with low-dose-rate slopes $n-1$. Rescaling onto the one-target $(n-1)$-th root coordinate $x = \gamma/\gamma_{\mathrm{eff},*}$ ($\gamma_{\mathrm{eff},*} = \gamma_*/n^{1/(n-1)}$) in Fig.~\ref{fig:spectrum}(c) collapses V79 ($n=5$) and the resolvable repairable fraction of mouse C3H 10T$_{1/2}$ cells ($\widetilde{\Psi}_{\mathrm{obs}} = 0.989,\ 0.813,\ 0.627$ at $55.6,\ 2.4,\ 0.49\ \mathrm{Gy/h}$, together with the fitted model points below $0.29\ \mathrm{Gy/h}$ where $\mu_1$ is masked by $\alpha_s$ scatter) onto the single WAM universal curve $x/(1+x)$ without adjustable parameters.

This collapse carries two biophysical and practical implications. First, although cultured cell death (repair timescale $\tau_{\mathrm{bio}} \approx 3$--$5\ \mathrm{h}$, $n=5$ simultaneous lesions) and stem-cell mutagenesis in vivo (turnover timescale $\tau_{\mathrm{bio}} \approx 13$--$14\ \mathrm{days}$, single-step clearance) differ in endpoint, biological level, timescale, and low-dose-rate exponent, their per-target saturation obeys the identical law $x/(1+x)$. Thus, steep multi-target dose-rate sparing is not a separate mechanism from WAM competition, but the \textbf{same first-order balance between damage induction and repair/clearance amplified through $n-1$ simultaneous target requirements}. Second, datasets across cell lines and tissues with distinct $n$, $\alpha_s$, and $\beta$ can now be compared on a single dimensionless axis $x = \gamma/\gamma_{\mathrm{eff},*}$ (or $\gamma/d_*$), condensing inter-system differences into a small set of interpretable quantities: effective boundary dose rate ($\gamma_{\mathrm{eff},*},\ d_*$) and baseline nonrepairable/spontaneous floors.

\section{Dynamical Validation on Continuous Low-Dose-Rate Survival (Wells \& Bedford, 1983)}
\label{sec:wells_bedford}

Because \citet{manabe2026scaling} tested only split-dose V79 data (acute pulses at $\gamma=7.22\ \mathrm{Gy/min}$ separated by repair intervals $\tau$), it remained essential to test how repairable and nonrepairable damage compete under genuine continuous low-dose-rate irradiation. We analyze the classic dataset of \citet{wells1983doserate} on contact-inhibited plateau-phase mouse C3H 10T$_{1/2}$ cells exposed to continuous $^{137}\mathrm{Cs}$ $\gamma$-rays across six dose rates ($55.6,\ 2.4,\ 0.49,\ 0.29,\ 0.17,\ 0.06\ \mathrm{Gy/h}$; $69$ PE-normalized survival points digitized from Fig.~11A--F). Using noncycling confluent cells eliminates mitotic proliferation and cell-cycle redistribution artifacts during prolonged exposures. Notably, the authors observed strong dose-rate sparing down to $0.49\ \mathrm{Gy/h}$, followed by an abrupt loss of dose-rate dependence at $\gamma \le 0.29\ \mathrm{Gy/h}$, where all three lowest dose rates converged onto a common exponential slope ($D_0 = 7.23,\ 7.56,\ 7.06\ \mathrm{Gy}$; mean $7.32\ \mathrm{Gy}$).

\begin{figure}[tbp]
\centering
\includegraphics[width=0.98\textwidth]{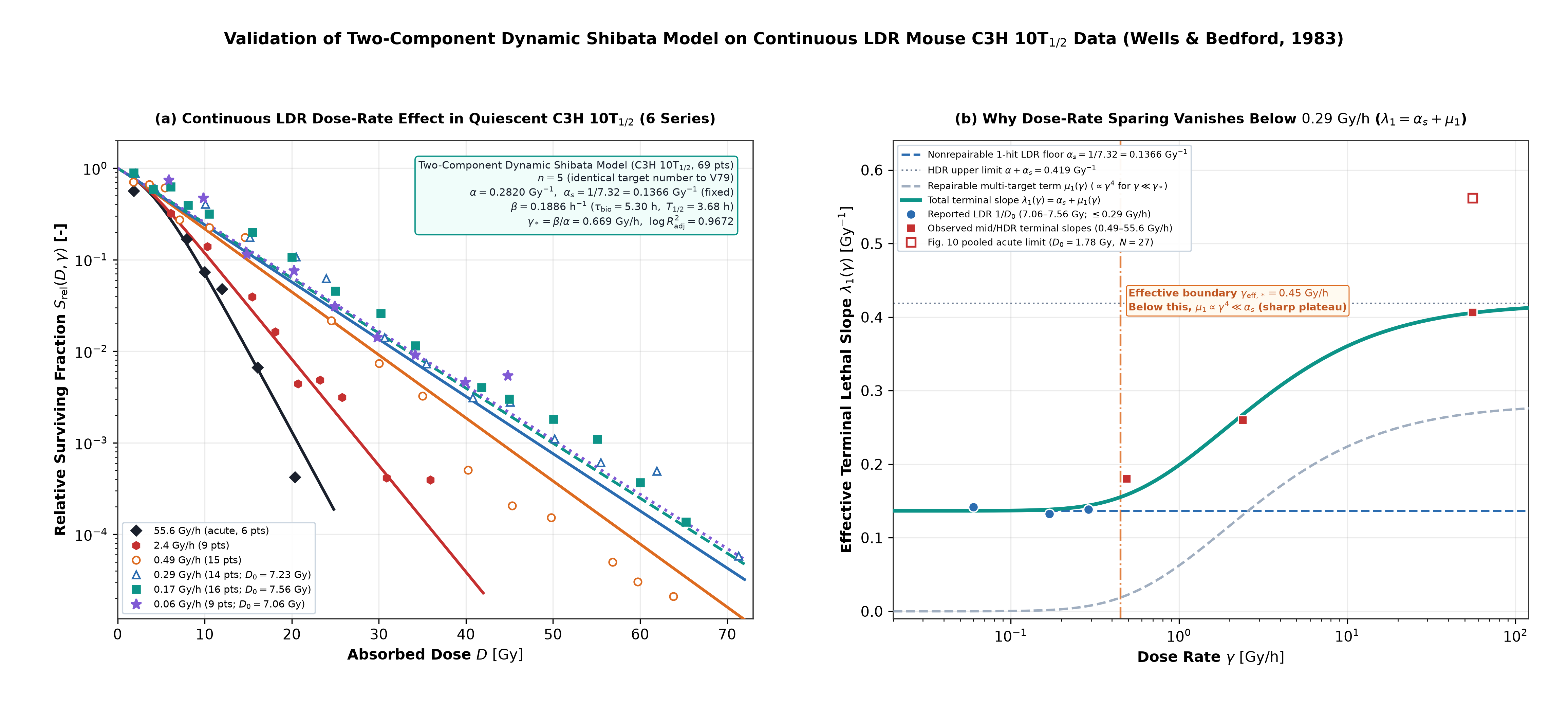}
\caption{Validation of the two-component dynamic Shibata model against quiescent mouse C3H 10T$_{1/2}$ cells (\citealp{wells1983doserate}; $6$ dose rates, $69$ points). (a) Simultaneous series-weighted fit of $(\alpha, \beta)$ with $\alpha_s = 1/7.32 = 0.1366\ \mathrm{Gy}^{-1}$ fixed ($n=5,\ \alpha=0.2820\ \mathrm{Gy}^{-1},\ \beta=0.1886\ \mathrm{h}^{-1},\ \log R_{\mathrm{adj}}^2=0.9672$). (b) Effective terminal slope $\lambda_1(\gamma) = \alpha_s + \mu_1(\gamma)$: below $\gamma_{\mathrm{eff},*}=0.447\ \mathrm{Gy/h}$, the repairable multi-target term $\mu_1 \propto \gamma^4$ drops steeply beneath the $\alpha_s$ plateau, explaining the abrupt convergence to $D_0 \approx 7.3\ \mathrm{Gy}$ at $\gamma \le 0.29\ \mathrm{Gy/h}$.}
\label{fig:wells_bedford_ldr}
\end{figure}

Fixing the nonrepairable single-hit rate at this empirical plateau value $\alpha_s = 1/7.32 = 0.1366\ \mathrm{Gy}^{-1}$ (avoiding extra free parameters), we fitted the two-component Shibata pencil~\eqref{eq:cell_pencil} simultaneously to log-survival across all six series with equal series weighting so that differences in sample count per series do not skew the fit. Scanning $n\in\{3, 4, 5, 6, 8, 10, 15, 20, 27\}$ shows a relatively broad minimum across $n=4$--$6$ (series-mean MSE: $1.706$ at $n=3$, $1.605$ at $n=4$, $1.598$ at $n=5$, $1.617$ at $n=6$, $1.735$ at $n=10$; pooled unweighted $\log R_{\mathrm{adj}}^2 \approx 0.968$ for both $n=5$ and $n=6$), with the global series-weighted minimum occurring at \textbf{$n=5$}---matching V79 split-dose survival. A single parameter set
\begin{gather*}
n = 5, \qquad \alpha = 0.2820\ \mathrm{Gy}^{-1}, \qquad
\alpha_s = 0.1366\ \mathrm{Gy}^{-1}\ (\text{fixed from data}), \\
\beta = 0.1886\ \mathrm{h}^{-1}\ \bigl(\tau_{\mathrm{bio}} = 5.30\ \mathrm{h},\ T_{1/2} = 3.68\ \mathrm{h}\bigr), \qquad
\gamma_* = 0.6688\ \mathrm{Gy/h}, \qquad
\gamma_{\mathrm{eff},*} = 0.4472\ \mathrm{Gy/h}
\end{gather*}
reproduces five orders of magnitude in survival ($10^0$--$10^{-5}$) across nearly three orders of magnitude in dose rate with $\log R_{\mathrm{adj}}^2 = 0.9672$ (Fig.~\ref{fig:wells_bedford_ldr}(a); freeing $\alpha_s$ yields nearly the same value, $0.127\ \mathrm{Gy}^{-1}$). The fitted repair time constant $\tau_{\mathrm{bio}} = 5.30\ \mathrm{h}$ aligns closely with the $\sim 6\ \mathrm{h}$ completion time of potentially lethal damage (PLD) repair directly measured in quiescent G1 C3H 10T$_{1/2}$ cells (\citealp{wells1983doserate}, Fig.~7) and with $2.80\ \mathrm{h}$ in cycling V79 cells. Moreover, extracting the repairable component $(1/D_{0,\mathrm{obs}} - \alpha_s)$ at the three dose rates where it is empirically separable ($55.6,\ 2.4,\ 0.49\ \mathrm{Gy/h}$) yields one-target scaled values $\widetilde{\Psi}_{\mathrm{obs}} = 0.989,\ 0.813,\ 0.627$, matching the WAM universal curve $x/(1+x)$ ($0.992,\ 0.843,\ 0.523$) in Fig.~\ref{fig:spectrum}(c) (for $\gamma \le 0.29\ \mathrm{Gy/h}$, $\mu_1 \ll \alpha_s$ falls within experimental scatter in $1/D_0$).

Figure~\ref{fig:wells_bedford_ldr}(b) clarifies intuitively why dose-rate sparing appears to vanish suddenly between $0.49$ and $0.29\ \mathrm{Gy/h}$ (\citealp{wells1983doserate}, Fig.~15). Below $\gamma_{\mathrm{eff},*} = 0.447\ \mathrm{Gy/h}$, intracellular repair outpaces damage accumulation, causing the five-target lethal contribution $\mu_1(\gamma)$ to drop with the fourth power of dose rate (Proposition~\ref{prop:nonrepairable_shift}(3)). Consequently, lowering $\gamma$ by a factor of only $1.7$ (from $0.49$ to $0.29\ \mathrm{Gy/h}$) suppresses $\mu_1$ from $0.022$ to $0.007\ \mathrm{Gy}^{-1}$, submerging it beneath the nonrepairable single-hit baseline $\alpha_s = 0.1366\ \mathrm{Gy}^{-1}$. Without any ad hoc threshold assumption, the model predicts $D_0 = 1/\lambda_1 = 6.95,\ 7.23,\ 7.32\ \mathrm{Gy}$ at $0.29,\ 0.17,\ 0.06\ \mathrm{Gy/h}$, in close agreement with the reported values ($7.23,\ 7.56,\ 7.06\ \mathrm{Gy}$; the pooled acute limit $N=27,\ D_0=1.78\ \mathrm{Gy}$ from Fig.~10 of \citealp{wells1983doserate} is also shown for reference). Unirradiated control plating-efficiency stability and monolayer turnover data from the same study are analyzed next alongside the spontaneous cell-death formulation.

\section{Spontaneous Cell-Death Extensions and Multi-Tier Empirical Validation}
\label{sec:spontaneous_full}

\subsection{Two Spontaneous Death Pathways and the Role of Plating-Efficiency Normalization}

In Fig.~\ref{fig:spectrum}(a), the in vivo WAM spectrum flattens to a constant turnover floor ($\propto\gamma^0$) as $\gamma \to 0$, whereas PE-normalized V79 ($\propto\gamma^5$) and C3H 10T$_{1/2}$ ($\propto\gamma^1$) spectra fall toward zero. This apparent discrepancy reflects how unirradiated control normalization interacts with two distinct physiological pathways of spontaneous cell loss qualitatively noted by \citet{manabe2026scaling}. First, \textbf{direct spontaneous death} (spontaneous apoptosis or basal cellular shedding from a monolayer or tissue; rate $\alpha_{s0} \ge 0\ [\mathrm{h}^{-1}]$) removes cells uniformly across all survival states regardless of accumulated SLD. Second, \textbf{endogenous SLD} (reactive oxygen species or replication-fork collapse generating lesions identical to radiation SLD; rate $\alpha_0 \ge 0\ [\mathrm{h}^{-1}]$) feeds directly into the same target-repair pathway as ionizing radiation.

When only direct spontaneous death ($\alpha_{s0}$) is present, normalizing surviving fractions by the unirradiated control plating efficiency (PE) removes it identically (proof in Appendix~\ref{app:proofs}):

\begin{proposition}[Plating-Efficiency Cancellation Law for Uniform Spontaneous Death]
\label{prop:pe_cancel}
Suppose a dose-rate-independent death rate $\alpha_{s0} \ge 0\ [\mathrm{h}^{-1}]$ acts uniformly on all surviving states ($0 \le i \le n-1$). Under any time-varying dose-rate protocol $\gamma(t) \ge 0$, absolute survival satisfies $S_{\mathrm{sp}}(t,\gamma) = e^{-\alpha_{s0}t}\,S_{\mathrm{MT}}(t,\gamma)$, where $S_{\mathrm{MT}}$ is the multi-target survival without spontaneous death. Dividing by the unirradiated control survival $\mathrm{PE}(0,t) = e^{-\alpha_{s0}t}$ yields
\begin{equation}
S_{\mathrm{rel}}(t,\gamma) \equiv \frac{S_{\mathrm{sp}}(t,\gamma)}{S_{\mathrm{sp}}(t,0)}
= \frac{e^{-\alpha_{s0}t}\,S_{\mathrm{MT}}(t,\gamma)}{e^{-\alpha_{s0}t}} = S_{\mathrm{MT}}(t,\gamma),
\label{eq:pe_cancel_brief}
\end{equation}
cancelling $e^{-\alpha_{s0}t}$ identically (when $\alpha_s > 0$ is also present, only $e^{-\alpha_{s0}t}$ cancels while $e^{-\alpha_s D(t)}$ remains intact).
\end{proposition}

By contrast, when endogenous SLD ($\alpha_0$) is included in the full cell-death matrix pencil,
\begin{equation}
M_{\mathrm{bio}}^{\mathrm{cell,full}} = -\bigl(\beta R + \alpha_0 F + \alpha_{s0} I\bigr), \qquad
M_{\mathrm{rad}}^{\mathrm{cell,full}} = -\bigl(\alpha F + \alpha_s I\bigr),
\label{eq:future_full_pencil}
\end{equation}
endogenous lesions share the exact same damage-repair operators $(F, R)$ as radiation lesions, creating a small nonzero steady-state SLD population even without irradiation. Converting $\alpha_0$ into an equivalent background dose rate $\gamma_0 \equiv \alpha_0/\alpha\ [\mathrm{Gy/h}]$ and defining the total effective dose rate $\gamma_{\mathrm{tot}} \equiv \gamma + \gamma_0$ makes this competition transparent:
\begin{equation}
-\bigl(M_{\mathrm{bio}}^{\mathrm{cell,full}} + \gamma M_{\mathrm{rad}}^{\mathrm{cell,full}}\bigr)
= (\alpha_0 + \alpha\gamma)F + \beta R + (\alpha_{s0} + \alpha_s\gamma)I
= \gamma_{\mathrm{tot}}\,A\!\left(\frac{\beta}{\gamma_{\mathrm{tot}}}\right) + (\alpha_{s0} + \alpha_s\gamma)I.
\label{eq:full_pencil_shift}
\end{equation}
Physically, endogenous SLD acts as if the cell is continuously exposed to a steady background radiation field $\gamma_0$. Writing $\omega_{\mathrm{MT}}(\gamma) \equiv \gamma\mu_1(\gamma)$ ($\gamma > 0$, $\omega_{\mathrm{MT}}(0)=0$) for the pure multi-target time-decay rate gives Theorem~\ref{thm:full_spontaneous_pencil} (proof based on $[F,R]\neq 0$ in Appendix~\ref{app:proofs}).

\begin{theorem}[Effective Dose-Rate Shift, PE-Cancellation Breakdown, and Spontaneous Death Floor]
\label{thm:full_spontaneous_pencil}
Fix $n\ge 2$, $\alpha,\beta>0$, and $\alpha_{s0},\alpha_s,\alpha_0 \ge 0$, and define $\gamma_0 \equiv \alpha_0/\alpha$, $x_0 \equiv \gamma_0/\gamma_{\mathrm{eff},*}$, and $x_{\mathrm{tot}} \equiv (\gamma+\gamma_0)/\gamma_{\mathrm{eff},*} = x + x_0$. Then Eq.~\eqref{eq:future_full_pencil} satisfies:
\begin{enumerate}
  \item \textbf{Effective dose-rate shift and universal collapse:} For all $\gamma\ge 0$, all time-domain decay rates obey
  \begin{equation}
  |\omega_k^{\mathrm{cell,full}}(\gamma)| = \alpha_{s0} + \alpha_s\gamma + (\gamma + \gamma_0)\,\mu_k(\gamma + \gamma_0)
  \qquad (k = 1,\dots,n).
  \label{eq:full_eig_shift}
  \end{equation}
  Consequently, the one-target repairable response $\widetilde{\Psi}_n(x+x_0)$ remains on the universal WAM curve $x_{\mathrm{tot}}/(1+x_{\mathrm{tot}})$ of Theorem~\ref{thm:one_target_collapse}, shifted horizontally by $x_0$.
  \item \textbf{Superadditive PE-cancellation breakdown:} Because $\mu_1(\gamma)$ increases strictly with $\gamma > 0$, simultaneous action of endogenous SLD ($\gamma_0 > 0$) and external radiation ($\gamma > 0$) produces strict superadditivity:
  \begin{equation}
  \delta\omega_{\mathrm{syn}}(\gamma;\gamma_0)
  \equiv \omega_{\mathrm{MT}}(\gamma+\gamma_0) - \omega_{\mathrm{MT}}(\gamma_0) - \omega_{\mathrm{MT}}(\gamma)
  > 0.
  \label{eq:superadditivity}
  \end{equation}
  Thus, unlike $\alpha_{s0}$, endogenous SLD cannot be fully cancelled by control PE normalization, generating an apparent low-dose-rate linear synergistic slope ($\gamma \ll \gamma_*$):
  \begin{equation}
  \alpha_{\mathrm{syn}}(\gamma_0)
  \equiv \left.\frac{d\omega_{\mathrm{MT}}}{d\gamma}\right|_{\gamma=\gamma_0}
  = \mu_1(\gamma_0) + \gamma_0\,\mu_1'(\gamma_0)
  \xrightarrow[\gamma_0\ll\gamma_*]{} n^2\alpha\left(\frac{\gamma_0}{\gamma_*}\right)^{n-1},
  \label{eq:alpha_syn}
  \end{equation}
  alongside a slight reduction in the acute survival shoulder due to pre-existing steady-state SLD.
  \item \textbf{Spontaneous death floor and WAM isomorphism:} Under unnormalized absolute tracking (as in vivo), expanding Eq.~\eqref{eq:full_eig_shift} at low dose rates ($\gamma\ll\gamma_*$) yields
  \begin{equation}
  |\omega_1^{\mathrm{cell,full}}(\gamma)|
  = \omega_0^{\mathrm{cell}} + \alpha_{\mathrm{eff}}\,\gamma + O(\gamma^2),
  \qquad
  \omega_0^{\mathrm{cell}} \equiv \alpha_{s0} + \omega_{\mathrm{MT}}(\gamma_0),
  \quad
  \alpha_{\mathrm{eff}} \equiv \alpha_s + \alpha_{\mathrm{syn}}(\gamma_0),
  \label{eq:full_ldr_asymptotic}
  \end{equation}
  algebraically isomorphic to $|\omega_{\mathrm{WAM}}(\gamma)| = b_0 + b_1\gamma$. For $\gamma_0 \ll \gamma_*$, multi-target lethality is suppressed as $(\gamma_0/\gamma_*)^n$, leaving $\omega_0^{\mathrm{cell}} \approx \alpha_{s0} + n\alpha_0(\gamma_0/\gamma_*)^{n-1}$. The crossover dose rate $d_*^{\mathrm{cell}} \equiv \omega_0^{\mathrm{cell}}/\alpha_{\mathrm{eff}} \approx \omega_0^{\mathrm{cell}}/\alpha_s$ (alongside $\gamma_{s0}\equiv\alpha_{s0}/\alpha_s$ and $\gamma_0\equiv\alpha_0/\alpha$) directly parallels $d_* = b_0/b_1$ and $d_a = a_0/a_1$ in the WAM model.
\end{enumerate}
\end{theorem}

The noncommutativity proof ($[F,R]\neq 0$) and numerical checks across $n\in\{2,3,5,10,20\}$ and $\gamma,\gamma_0\in[10^{-4},10]\ \mathrm{Gy/h}$ are given in Appendix~\ref{app:proofs}.

\subsection{Empirical Magnitudes Across Six Primary Datasets}
\label{subsec:spontaneous_validation}

To establish biological magnitudes for $\alpha_{s0}$ and $\alpha_0$ and map how radiation scales from natural background levels (world-average effective dose rate $2.4\ \mathrm{mSv/yr}$; low-LET $w_R=1$ reference upper bound $\approx 2.74\times 10^{-7}\ \mathrm{Gy/h}$) to high dose rates, we extracted quantitative estimates from six primary experimental studies (Table~\ref{tab:spontaneous_data}, Fig.~\ref{fig:spontaneous_complete}; conversion formulas in Appendix~\ref{app:params}):

\begin{enumerate}
  \item \textbf{Spontaneous death and PE masking in cultured cells \citep{hertveldt1997flow,boreham2000doserate,wells1983doserate}:} In human peripheral blood lymphocytes cultured without exogenous cytokines, unirradiated apoptosis progresses over $24$--$48\ \mathrm{h}$ at $\alpha_{s0} = (2.66\text{--}4.65)\times 10^{-3}\ \mathrm{h}^{-1}$ (mean lifetime $9$--$16\ \mathrm{days}$), corresponding to $\gamma_{s0} = 8.36\text{--}14.5\ \mathrm{mGy/h}$---above the UNSCEAR low-dose-rate benchmark of $6\ \mathrm{mGy/h}$ \citep{hertveldt1997flow}. In continuous low-dose-rate exposures of the same cell type \citep{boreham2000doserate}, apoptotic sparing transitions at $\gamma_{\mathrm{eff},*}^{\mathrm{apop}} \approx 0.090$--$0.174\ \mathrm{Gy/h}$, while dividing control micronucleus yields by ex vivo culture duration ($72$--$96\ \mathrm{h}$) indicates $\gamma_{0,\mathrm{MN}} = 3.40$--$4.18\ \mathrm{mGy/h}$ (an upper-bound estimate relative to in vivo production rates because pre-sampling accumulation may contribute) (Fig.~\ref{fig:spontaneous_complete}(c)). Conversely, in plateau-phase mouse C3H 10T$_{1/2}$ cells \citep{wells1983doserate}, control PE ($\approx 0.30$) and acute shoulders stay invariant over $49\ \mathrm{days}$ ($|\alpha_{s0,\mathrm{net}}|\le 2.82\times 10^{-4}\ \mathrm{h}^{-1}$), yet labeling data reveal $17$--$36\%$ cell replacement every $5\ \mathrm{days}$ at constant cell density, implying continuous monolayer shedding at $k_{\mathrm{loss}} = (1.31\text{--}2.56)\times 10^{-3}\ \mathrm{h}^{-1}$ ($16$--$32\ \mathrm{days}$). The coexistence of rapid cell shedding with stable PE directly exemplifies Proposition~\ref{prop:pe_cancel}.
  \item \textbf{Human tissue turnover vs.\ WAM elimination floor \citep{sender2021turnover}:} Converting adult human cellular lifetimes $\tau$ via $\alpha_{s0}^{\mathrm{in\,vivo}} = 1/(24\tau)$ spans a broad hierarchy: blood neutrophils ($\tau=0.9\ \mathrm{d}$: $4.63\times 10^{-2}\ \mathrm{h}^{-1}$), renewing epithelia of colon, small intestine, stomach, and epidermis ($3.4$--$32.4\ \mathrm{d}$: $1.29\times 10^{-3}$--$1.23\times 10^{-2}\ \mathrm{h}^{-1}$), and long-lived mature B cells, erythrocytes, and mature T cells ($60$--$350\ \mathrm{d}$: $1.19\times 10^{-4}$--$6.94\times 10^{-4}\ \mathrm{h}^{-1}$). Notably, gastrointestinal epithelial turnover ($1.3\times 10^{-3}$--$1.2\times 10^{-2}\ \mathrm{h}^{-1}$) coincides closely with the mouse spermatogonia WAM turnover floor $b_0 = (3.00\text{--}3.20)\times 10^{-3}\ \mathrm{h}^{-1}$, whereas cytokine-deprived lymphocytes die $4$--$40\times$ faster in vitro than mature B/T cells turn over in vivo (Fig.~\ref{fig:spontaneous_complete}(a)). Bridging in vitro to in vivo therefore requires accounting for microenvironmental turnover floors alongside intrinsic cellular radiosensitivity.
  \item \textbf{Endogenous DSBs and three-order multi-target shielding \citep{vilenchik2003endogenous,rothkamm2003evidence}:} Proliferating human cells suffer roughly $50$ endogenous DSBs per cell cycle \citep{vilenchik2003endogenous}, equivalent to $\gamma_0^{\mathrm{S}} = 0.278\ \mathrm{Gy/h}$ during a $6\ \mathrm{h}$ S phase or $\gamma_0^{\mathrm{cyc}} = 0.0694\ \mathrm{Gy/h}$ averaged over $24\ \mathrm{h}$. Under single-target killing, this endogenous load alone would trigger rapid spontaneous death ($\alpha_0 = 4.97\times 10^{-2}\ \mathrm{h}^{-1}$, $\sim 20\ \mathrm{h}$ lifetime). Under Theorem~\ref{thm:full_spontaneous_pencil} with $n=5$, however, spontaneous multi-target lethality drops to $\omega_{\mathrm{MT}}(\gamma_0^{\mathrm{cyc}}) = 4.67\times 10^{-5}\ \mathrm{h}^{-1}$---a \textbf{$1{,}065$-fold} reduction ($2{,}898$-fold under C3H parameters) (Fig.~\ref{fig:spontaneous_complete}(b)). Thus, \textbf{requiring multiple targets to be damaged simultaneously acts as an intrinsic $>10^3$-fold shield against endogenous DSBs} during proliferation (while steady SLD in S phase slightly reduces $5\ \mathrm{Gy}$ acute survival by $\sim 33\%$). In quiescent G1 fibroblasts \citep{rothkamm2003evidence}, basal DSBs fall to $\sim 0.05$ per cell ($\gamma_0^{\mathrm{G1,fast}} = 0.269$--$0.511\ \mathrm{mGy/h}$; slow persistence $4.3\times 10^{-3}$--$0.015\ \mathrm{mGy/h}$), rendering multi-target spontaneous death ($9.99\times 10^{-18}\ \mathrm{h}^{-1}$) and acute shoulder shifts ($<0.1\%$: $0.02\%$ for C3H, $0.097\%$ for V79) negligible---consistent with the stable acute shoulders observed across $49\ \mathrm{days}$ in \citet{wells1983doserate}.
\end{enumerate}

\begin{table}[tbp]
\centering
\caption{Spontaneous cell-death and endogenous damage parameters extracted from six primary experimental datasets.}
\label{tab:spontaneous_data}
\footnotesize
\renewcommand{\arraystretch}{1.24}
\begin{tabularx}{\textwidth}{@{}>{\raggedright\arraybackslash}p{3.4cm}>{\raggedright\arraybackslash}p{3.3cm}>{\raggedright\arraybackslash}p{4.3cm}>{\raggedright\arraybackslash}X@{}}
\toprule
System \& Source & Primary Observable & Identified $\alpha_{s0}$ or $\gamma_0$ & Equivalent Dose Rate \& Implication \\
\midrule
Human PBMC apoptosis\newline (\citealp{hertveldt1997flow}) &
$0\ \mathrm{Gy}$: AnnV$^+$ $7.0\%\ (24\mathrm{h})\to 12.0\%\ (48\mathrm{h})$; $\mathrm{DiOC}_6$ $9.5\%\to 20.0\%$ &
$\alpha_{s0} = 2.66\text{--}4.65\times 10^{-3}\ \mathrm{h}^{-1}$\newline ($\tau = 9.0\text{--}15.6\ \mathrm{d}$) &
$\gamma_{s0}=8.36\text{--}14.5\ \mathrm{mGy/h}$ for $\alpha_{\mathrm{rad}}\approx 0.32\ \mathrm{Gy}^{-1}$ ($4.9\text{--}7.8\ \mathrm{mGy/h}$ at $0\text{--}0.2\ \mathrm{Gy}$) \\
Human lymphocyte LDR/MN\newline (\citealp{boreham2000doserate}) &
FADU drop $0.29\to 0.15\ \mathrm{cGy/min}$; control MN $3.7\%\ (72\mathrm{h}),\ 6.0\%\ (96\mathrm{h})$ &
$\gamma_{\mathrm{eff},*}^{\mathrm{apop}}\approx 0.090\text{--}0.174\ \mathrm{Gy/h}$;\newline $\mathrm{DD}_{\mathrm{MN}} = 0.245\text{--}0.402\ \mathrm{Gy}$ &
$\gamma_{0,\mathrm{MN}} = 3.40\text{--}4.18\ \mathrm{mGy/h}$ ($k_{\mathrm{rad}}=0.1541\ \mathrm{Gy}^{-1}$; ex vivo upper bound) \\
Mouse C3H 10T$_{1/2}$ quiescent\newline (\citealp{wells1983doserate}) &
Stable PE ($49\ \mathrm{d}$, mean $0.30$); $17\text{--}36\%$ turnover per $5\ \mathrm{d}$ MC at constant count &
$|\alpha_{s0,\mathrm{net}}|\le 2.82\times 10^{-4}\ \mathrm{h}^{-1}$;\newline shedding $k_{\mathrm{loss}}=(1.31\text{--}2.56)\times 10^{-3}\ \mathrm{h}^{-1}$ &
Masked by PE norm.\ (Prop.~\ref{prop:pe_cancel}); $d_*^{\mathrm{cell}}=9.6\text{--}18.8\ \mathrm{mGy/h}$ \\
Human in vivo turnover\newline (\citealp{sender2021turnover}) &
$\tau$: neutrophils $0.9\ \mathrm{d}$, colon $3.4\ \mathrm{d}$, small int.\ $5.3\ \mathrm{d}$, stomach $13\ \mathrm{d}$, skin $32.4\ \mathrm{d}$, B $60\ \mathrm{d}$, T $350\ \mathrm{d}$ &
$\alpha_{s0}^{\mathrm{in\,vivo}} = 1.19\times 10^{-4}\text{--}4.63\times 10^{-2}\ \mathrm{h}^{-1}$\newline (epithelia $1.3\times 10^{-3}\text{--}1.2\times 10^{-2}\ \mathrm{h}^{-1}$) &
Matches mouse WAM $b_0\approx 3\times 10^{-3}\ \mathrm{h}^{-1}$; C3H $\alpha_s$ ref.: $d_*^{\mathrm{cell}}=0.87\text{--}89.7\ \mathrm{mGy/h}$ (T--colon; neut.\ $339$, epithelia $9.4\text{--}89.7$) \\
Proliferating endogenous DSB\newline (\citealp{vilenchik2003endogenous}) &
$50\ \mathrm{EDSB/cycle}$, $30\ \mathrm{DSB/Gy}$ (ratio $1.67\ \mathrm{Gy}$; reported $\mathrm{DD}\approx 1.5\ \mathrm{Gy}$) &
$\gamma_0^{\mathrm{cyc}}=0.0694\ \mathrm{Gy/h}$, $\gamma_0^{\mathrm{S}}=0.278\ \mathrm{Gy/h}$\newline (V79 $\alpha_0=0.0497\ \mathrm{h}^{-1}$) &
V79 $n=5$: $\omega_{\mathrm{MT}}(\gamma_0^{\mathrm{cyc}})=4.67\times 10^{-5}\ \mathrm{h}^{-1}$ (\textbf{1,065$\times$} shield), $\alpha_{\mathrm{syn}}=2.92\times 10^{-3}\ \mathrm{Gy}^{-1}$ \\
Quiescent G1 endogenous DSB\newline (\citealp{rothkamm2003evidence}) &
Unirradiated $\gamma$-H2AX $0.04\text{--}0.06\ \mathrm{foci/cell}$ ($35\ \mathrm{DSB/Gy}$) &
$\gamma_0^{\mathrm{G1,fast}} = 0.269\text{--}0.511\ \mathrm{mGy/h}$;\newline $\gamma_0^{\mathrm{G1,slow}} = 4.3\times 10^{-3}\text{--}0.015\ \mathrm{mGy/h}$ &
C3H $\omega_{\mathrm{MT}}=9.99\times 10^{-18}\ \mathrm{h}^{-1},\ \alpha_{\mathrm{syn}}=1.85\times 10^{-13}\ \mathrm{Gy}^{-1}$ (negligible) \\
\bottomrule
\end{tabularx}
\end{table}

\begin{figure}[tbp]
\centering
\includegraphics[width=0.98\textwidth,height=0.72\textheight,keepaspectratio]{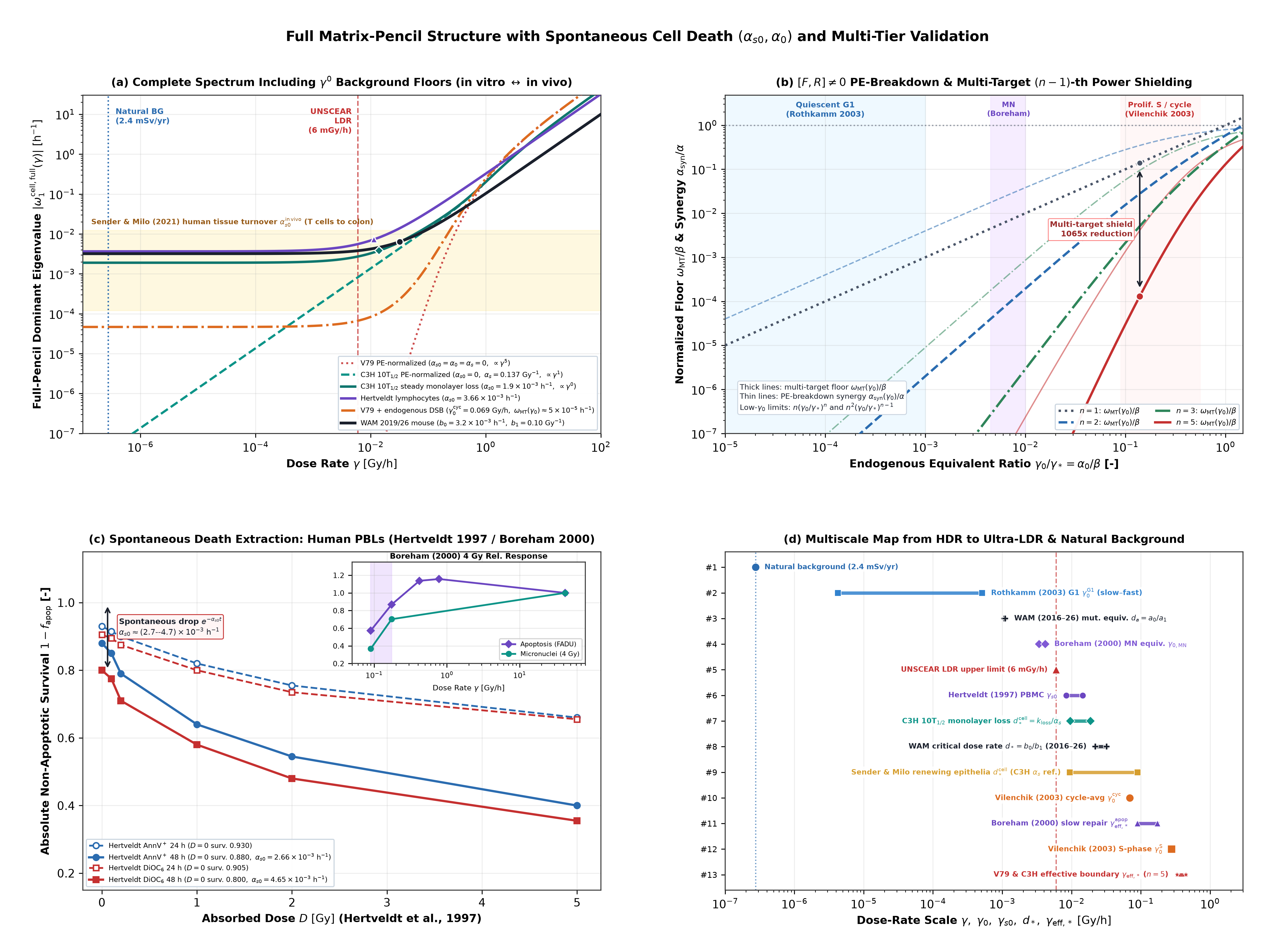}
\caption{Full spontaneous cell-death $(\alpha_{s0}, \alpha_0)$ framework validated against six primary datasets. (a) Unified time-domain relaxation spectrum combining PE-normalized curves (V79 $\propto\gamma^5$, C3H 10T$_{1/2}$ $\propto\gamma^1$), monolayer shedding, PBMC $\alpha_{s0}$, human tissue turnover ($\propto\gamma^0$), and Vilenchik endogenous DSB floor $\omega_{\mathrm{MT}}(\gamma_0^{\mathrm{cyc}})$. (b) Multi-target $(n-1)$-th power shielding and PE-breakdown synergy $\alpha_{\mathrm{syn}}(\gamma_0)$ caused by $[F,R]\neq 0$: negligible in quiescent G1 (Rothkamm) and $1{,}065$-fold suppressed at $n=5$ even during proliferation (Vilenchik). (c) Unirradiated survival decay $e^{-\alpha_{s0}t}$ in human PBMCs (\citealp{hertveldt1997flow}) and $4\ \mathrm{Gy}$ continuous LDR apoptosis/MN sparing (\citealp{boreham2000doserate}, inset). (d) Multiscale equivalent dose-rate map from natural background ($2.4\ \mathrm{mSv/yr}$, $w_R=1$) to $\gamma_{\mathrm{eff},*}$.}
\label{fig:spontaneous_complete}
\end{figure}

\section{Discussion}
\label{sec:discussion}

\subsection{Extrapolation to Ultra-Low Dose Rates and Bridging In Vitro to In Vivo}
\label{subsec:extrapolation_ab}

Theorem~\ref{thm:full_spontaneous_pencil} and Section~\ref{subsec:spontaneous_validation} provide concrete biological insight into two central challenges: extrapolating high-dose-rate findings down to natural background levels and linking cultured cells to living tissues. First, regarding ultra-low-dose-rate extrapolation toward natural background ($2.4\ \mathrm{mSv/yr}\approx 2.74\times 10^{-7}\ \mathrm{Gy/h}$ for $w_R=1$), Fig.~\ref{fig:spontaneous_complete}(d) shows that even the endogenous DSB load of quiescent G1 cells ($4.3\times 10^{-6}$--$5.1\times 10^{-4}\ \mathrm{Gy/h}$) exceeds natural background by $1$--$3$ orders of magnitude. Moreover, key physiological baselines---in vivo mutagenesis ($d_a = 1.07$--$1.10\ \mathrm{mGy/h}$, turnover $d_* = 22.1$--$32.0\ \mathrm{mGy/h}$), human lymphocyte micronuclei ($3.4$--$4.2\ \mathrm{mGy/h}$) and apoptosis ($8.4$--$14.5\ \mathrm{mGy/h}$), and human epithelial turnover (order-of-magnitude conversion $9.4$--$89.7\ \mathrm{mGy/h}$ using mouse C3H $\alpha_s$ as reference)---all cluster around $1$--$10\ \mathrm{mGy/h}$, straddling the UNSCEAR low-dose-rate boundary ($6\ \mathrm{mGy/h}$). Below this boundary, both cell death and mutagenesis become governed increasingly by endogenous metabolic stress and basal cell turnover rather than external radiation alone, explaining why naive linear extrapolation from acute high-dose-rate data breaks down.

Second, the experimental findings of \citet{rothkamm2003evidence} clarify the in vitro--in vivo connection. Persistent DSBs induced at very low doses ($\sim 1.2\ \mathrm{mGy}$) remain unrepaired in nondividing quiescent cells, yet are selectively cleared via cell death or micronucleation once proliferation resumes. Within our unified matrix pencil, the nonrepairable single-hit component ($\alpha_s$) in cultured cells and the competitive elimination plus basal turnover terms ($b_0, b_1$) in the in vivo WAM model represent this shared biological mechanism of selective damaged-cell clearance. While per-unit-dose radiosensitivity stays within a common $0.1$--$1\ \mathrm{Gy}^{-1}$ band across tiers, the governing biological recovery/clearance timescale shifts from hours (intracellular DNA repair) in vitro to days or weeks (tissue turnover) in vivo.

\subsection{Relation to Prior Work, Species Extrapolation Framework, and Limitations}

In relation to \citet{manabe2026scaling}---which derived chromosome-arm target sizes, genome-size scaling amplification, apparent biphasic recovery, and damage-hierarchy laws from split-dose survival in V79 cells---the present study contributes four complementary advances: (1) unifying cell death and WAM mutagenesis within an augmented time-domain matrix pencil; (2) sharpening the spectral upper bound and proving uniform $(n-1)$-th root collapse onto the WAM universal curve (Theorem~\ref{thm:one_target_collapse}); (3) validating the two-component dynamic pencil on continuous low-dose-rate mouse C3H 10T$_{1/2}$ survival ($6$ dose rates, $69$ points) and explaining its abrupt plateau transition; and (4) formulating direct vs.\ endogenous spontaneous death pathways and calibrating both against six primary datasets.

By cleanly separating physical damage-induction sensitivity from biological timescales (SLD repair, tissue turnover, spontaneous baselines) and aligning distinct target numbers onto a common dimensionless axis, this study establishes the mathematical groundwork for animal-to-human extrapolation. Future work will integrate mouse spermatogonial/somatic parameters with human tissue-turnover and cellular-radiosensitivity datasets to carry out quantitative human risk projections. Important limitations remaining for future extension include transient cell-cycle redistribution dips during intermediate split-dose intervals \citep{elkind1984repair,manabe2026scaling} and unstable clonal expansion regimes in multi-stage carcinogenesis \citep{brenner1998linear,manabe2015whack}.

\section{Conclusion}
\label{sec:conclusion}

We have unified the dynamic Shibata cell-death model and the inhomogeneous WAM mutagenesis model under a common time-domain matrix pencil using an augmented state vector, establishing five main results extending \citet{manabe2026scaling}:

\begin{enumerate}
  \item \textbf{Unified time-domain dynamics and three low-dose-rate asymptotics:} Comparing per-unit-time relaxation rates $|\omega_1(\gamma)|$ reveals a common $0.1$--$1\ \mathrm{Gy}^{-1}$ sensitivity band at high dose rates, splitting cleanly at low dose rates into tissue turnover ($\propto\gamma^0$; comparing \citealp{wada2016ddref} and 2019/2026 WGS WAM fits), nonrepairable single-hit lethality ($\propto\gamma^1$), and pure multi-target repair ($\propto\gamma^n$).
  \item \textbf{Variational bound sharpening and uniform one-target collapse (Theorem~\ref{thm:one_target_collapse}):} A Rayleigh--Ritz truncated steady-state bound removes the high-dose-rate $n$-fold excess, and rescaling via the $(n-1)$-th root and $\gamma_{\mathrm{eff},*} = \gamma_*/n^{1/(n-1)}$ collapses arbitrary-$n$ multi-target curves uniformly onto $x/(1+x)$ (max deviation $1.85\%$ at $n=5$).
  \item \textbf{Continuous low-dose-rate mouse survival validation (Proposition~\ref{prop:nonrepairable_shift}):} Adding $-\alpha_s I$ preserves one-target collapse invariance and explains the sudden transition to a nonrepairable plateau below $0.29\ \mathrm{Gy/h}$ in quiescent C3H 10T$_{1/2}$ cells (\citealp{wells1983doserate}; $n=5$, $\log R_{\mathrm{adj}}^2 = 0.9672$) without ad hoc thresholds.
  \item \textbf{Complete spontaneous cell-death pencil (Proposition~\ref{prop:pe_cancel}, Theorem~\ref{thm:full_spontaneous_pencil}):} Plating-efficiency normalization cancels direct spontaneous death $\alpha_{s0}$ identically, whereas endogenous SLD $\alpha_0$ induces an equivalent background dose-rate shift, superadditive cancellation breakdown, and a WAM-isomorphic spontaneous death floor.
  \item \textbf{Quantitative calibration across six primary datasets:} Analysis of \citet{hertveldt1997flow}, \citet{boreham2000doserate}, \citet{wells1983doserate}, \citet{sender2021turnover}, \citet{vilenchik2003endogenous}, and \citet{rothkamm2003evidence} demonstrates $>10^3$-fold multi-target shielding against endogenous DSBs during proliferation and maps spontaneous biological baselines clustering near $1$--$10\ \mathrm{mGy/h}$, preparing a quantitative foundation for future inter-species human extrapolation.
\end{enumerate}

\section*{Funding Sources}
This work was supported by JSPS KAKENHI Grant Number 26K08245, and by the Environmental Radioactivity Research Network Center (ERAN; grant number P-26-43).

\section*{Data and Code Availability}
All experimental data analyzed in this work are taken verbatim from the cited primary publications. Python scripts for numerical verification of Theorems~\ref{thm:one_target_collapse} and \ref{thm:full_spontaneous_pencil}, Wells--Bedford parameter fitting, and figure generation are available from the corresponding author upon reasonable request.

\section*{Declaration of Generative AI Use}
Interactive generative AI (Google Gemini / Antigravity) was used as an auxiliary tool in drafting numerical verification scripts, generating figures, and refining manuscript structure and English exposition. All mathematical proofs, numerical calculations, biophysical interpretations, reference verifications, and the final content of this work are the sole responsibility of the authors.

\appendix
\counterwithin{equation}{section}
\counterwithin{figure}{section}
\counterwithin{table}{section}
\renewcommand{\theequation}{\Alph{section}.\arabic{equation}}
\renewcommand{\thefigure}{\Alph{section}.\arabic{figure}}
\renewcommand{\thetable}{\Alph{section}.\arabic{table}}
\renewcommand{\thetheorem}{\Alph{section}.\arabic{theorem}}
\renewcommand{\thelemma}{\Alph{section}.\arabic{lemma}}
\renewcommand{\thecorollary}{\Alph{section}.\arabic{corollary}}
\renewcommand{\theproposition}{\Alph{section}.\arabic{proposition}}

\section{Augmented Matrix Pencil, Nomenclature, and Cancellation-Free Ultra-Low-Dose-Rate Evaluation}
\label{app:notation}

Table~\ref{tab:notation} summarizes all symbols and units used in the main text. Any inhomogeneous linear system $\frac{d\mathbf{y}}{dt} = (K_{\mathrm{bio}}\mathbf{y}+\mathbf{s}_{\mathrm{bio}}) + \gamma(K_{\mathrm{rad}}\mathbf{y}+\mathbf{s}_{\mathrm{rad}})$ reduces to the homogeneous pencil~\eqref{eq:unified_pencil} via $\mathbf{x}(t) = (\mathbf{y}(t)^T, 1)^T$:
\[
M_{\mathrm{bio}} = \begin{pmatrix} K_{\mathrm{bio}} & \mathbf{s}_{\mathrm{bio}} \\ \mathbf{0}^T & 0 \end{pmatrix}, \qquad
M_{\mathrm{rad}} = \begin{pmatrix} K_{\mathrm{rad}} & \mathbf{s}_{\mathrm{rad}} \\ \mathbf{0}^T & 0 \end{pmatrix}.
\]

Following \citet{manabe2026scaling}, the nonzero entries of the $n\times n$ damage-induction and repair matrices $F, R$ ($0\le i\le n-1$) in the Shibata model are
\begin{equation}
F_{i,i} = n-i, \qquad F_{i+1,i} = -(n-i), \qquad
R_{i,i} = i, \qquad R_{i,i+1} = -(i+1).
\label{eq:FR_def}
\end{equation}
At ultra-low dose rates ($\gamma \ll \gamma_*$, i.e., $b=\beta/\gamma \gg \alpha$), $\mu_1(\gamma) \sim n\alpha(\gamma/\gamma_*)^{n-1}$ becomes orders of magnitude smaller than $\mu_n \approx (n-1)b$, causing floating-point cancellation in direct eigensolvers. Applying the diagonal similarity transform $W A(b) W^{-1}$ produces the irreducible real symmetric tridiagonal matrix $A_{\mathrm{sym}}(b)$ with diagonal $(n-i)\alpha + ib$ and off-diagonal $-\sqrt{(n-i)(i+1)\alpha b}$. Combining the well-conditioned upper eigenvalues $\mu_2,\dots,\mu_n$ with the exact determinant invariant $\det A(b)=n!\alpha^n$ \citep{manabe2026scaling} yields
\begin{equation}
\mu_1(\gamma) = \frac{n!\,\alpha^n}{\prod_{k=2}^n \mu_k(\gamma)},
\label{eq:mu1_det_trick}
\end{equation}
applied whenever $\mu_1 \le 10^{-6}\mu_n$ to compute Figs.~\ref{fig:thm31_validation}--\ref{fig:spontaneous_complete} without precision loss \citep{parlett1998symmetric,horn2013matrix}.

\begin{table}[tbp]
\centering
\caption{Summary of mathematical symbols, units, and physical/biological definitions.}
\label{tab:notation}
\footnotesize
\renewcommand{\arraystretch}{1.24}
\begin{tabularx}{\textwidth}{@{}>{\raggedright\arraybackslash}p{3.4cm}>{\raggedright\arraybackslash}p{2.3cm}>{\raggedright\arraybackslash}X@{}}
\toprule
Symbol & Units & Physical / Biological Definition \\
\midrule
$\gamma,\ D,\ t$ & $\mathrm{Gy/h},\ \mathrm{Gy},\ \mathrm{h}$ & Constant dose rate, absorbed dose ($D=\gamma t$), exposure time ($\mathrm{mGy/day}=24{,}000\,\gamma$) \\
$M_{\mathrm{bio}},\ M_{\mathrm{rad}}$ & $\mathrm{h}^{-1},\ \mathrm{Gy}^{-1}$ & Biological process generator, radiation-proportional response operator \\
$\omega_1(\gamma),\ \lambda_1(\gamma)$ & $\mathrm{h}^{-1},\ \mathrm{Gy}^{-1}$ & Dominant time-domain eigenvalue (relaxation rate), minimal dose-domain slope $\lambda_1=-\omega_1/\gamma$ \\
$n,\ \alpha,\ \beta$ & $-,\ \mathrm{Gy}^{-1},\ \mathrm{h}^{-1}$ & Target number, per-target damage rate, per-target repair rate ($b \equiv \beta/\gamma\ [\mathrm{Gy}^{-1}]$) \\
$\alpha_s,\ \alpha_{s0},\ \alpha_0$ & $\mathrm{Gy}^{-1},\ \mathrm{h}^{-1},\ \mathrm{h}^{-1}$ & Nonrepairable 1-hit rate, direct spontaneous death rate, endogenous SLD rate \\
$\mu_k(\gamma),\ A(b)$ & $\mathrm{Gy}^{-1}$ & Eigenvalues of $A(b)=\alpha F + b R$ ($0 < \mu_1 < \mu_2 < \dots < \mu_n$) \\
$\omega_{\mathrm{MT}}(\gamma),\ \omega_0^{\mathrm{cell}},\ \alpha_{\mathrm{syn}}$ & $\mathrm{h}^{-1},\ \mathrm{h}^{-1},\ \mathrm{Gy}^{-1}$ & Multi-target decay $\gamma\mu_1(\gamma)$, spontaneous cell-death floor $\alpha_{s0}+\omega_{\mathrm{MT}}(\gamma_0)$, synergy slope $\omega_{\mathrm{MT}}'(\gamma_0)$ \\
$\gamma_*,\ c_n,\ \gamma_{\mathrm{eff},*}$ & $\mathrm{Gy/h},\ -,\ \mathrm{Gy/h}$ & Characteristic dose rate $\beta/\alpha$, scaling factor $n^{1/(n-1)}$, effective boundary $\gamma_*/c_n$ \\
$\gamma_0,\ \gamma_{s0},\ d_*^{\mathrm{cell}}$ & $\mathrm{Gy/h}$ & Endogenous SLD equiv.\ $\alpha_0/\alpha$, spontaneous death equiv.\ $\alpha_{s0}/\alpha_s$, critical rate $\omega_0^{\mathrm{cell}}/\alpha_{\mathrm{eff}}$ \\
$x,\ x_0,\ x_{\mathrm{tot}}$ & $-$ & Dimensionless dose rate $\gamma/\gamma_{\mathrm{eff},*}$, endogenous shift $\gamma_0/\gamma_{\mathrm{eff},*}$, total $x+x_0$ \\
$a_0, a_1;\ b_0, b_1;\ d_*,\ d_a$ & $\mathrm{h}^{-1},\ \mathrm{Gy}^{-1},$\newline $\mathrm{Gy/h}$ & WAM spontaneous/induced mutation rates, turnover/clearance rates, critical rates $d_*=b_0/b_1,\ d_a=a_0/a_1$ \\
$\Phi_{\mathrm{WAM}},\ \Psi_n,\ \widetilde{\Psi}_n$ & $-$ & WAM excess ratio $\frac{\tilde{\gamma}}{1+\tilde{\gamma}}$, normalized slope $\frac{\mu_1}{\alpha}$, one-target root $(\frac{\mu_1}{\alpha})^{\frac{1}{n-1}}$ \\
\bottomrule
\end{tabularx}
\end{table}

\section{Complete Proofs of Theorems~\ref{thm:one_target_collapse} and \ref{thm:full_spontaneous_pencil} and Propositions~\ref{prop:nonrepairable_shift} and \ref{prop:pe_cancel}}
\label{app:proofs}

\begin{proof}[Proof of Theorem~\ref{thm:one_target_collapse}]
\textbf{(1) Rayleigh--Ritz variational upper bound:} Consider the $(n+1)\times(n+1)$ reversible birth--death matrix $\bar{A}(b)$ with hypothetical recovery from state $n$ (entries extended to $0\le i\le n$ in Eq.~\eqref{eq:FR_def}). Because it describes $n$ independent two-state targets with steady damage probability $q=\alpha/(\alpha+b)=\gamma/(\gamma+\gamma_*)$, it possesses the unique binomial stationary vector $\pi_i = \binom{n}{i}q^i(1-q)^{n-i}$ satisfying $\bar{A}(b)\boldsymbol{\pi}=\mathbf{0}$. Symmetrizing via $\bar{W}=\mathrm{diag}(\pi_0^{-1/2},\dots,\pi_n^{-1/2})$ yields $\bar{A}_{\mathrm{sym}}(b) = \bar{W}\bar{A}(b)\bar{W}^{-1}$, whose leading $n\times n$ principal submatrix coincides with $A_{\mathrm{sym}}(b)$, and $\bar{A}_{\mathrm{sym}}\mathbf{z}=\mathbf{0}$ for $\mathbf{z} \equiv (\sqrt{\pi_0},\dots,\sqrt{\pi_n})^T$.

Truncate $\mathbf{z}$ to surviving states $\{0,\dots,n-1\}$ to form the trial vector $\tilde{\mathbf{z}}\equiv(\sqrt{\pi_0},\dots,\sqrt{\pi_{n-1}})^T$. In $\bar{A}_{\mathrm{sym}}$, the sole off-diagonal coupling between $\{0,\dots,n-1\}$ and state $n$ is at entry $(n-1,n)$ with weight $-\sqrt{n\alpha b}$. Hence the first $n$ rows of $\bar{A}_{\mathrm{sym}}\mathbf{z}=\mathbf{0}$ give
\[
A_{\mathrm{sym}}\tilde{\mathbf{z}} = \bigl(0,\dots,0,\;\sqrt{n\alpha b\,\pi_n}\bigr)^T.
\]
Detailed balance $\pi_n n b = \pi_{n-1}\alpha$ simplifies $\sqrt{n\alpha b\,\pi_n} = \alpha\sqrt{\pi_{n-1}}$, so the Rayleigh quotient evaluates in closed form:
\[
R(\tilde{\mathbf{z}}) \equiv \frac{\tilde{\mathbf{z}}^T A_{\mathrm{sym}}\tilde{\mathbf{z}}}{\tilde{\mathbf{z}}^T\tilde{\mathbf{z}}}
= \frac{\alpha\,\pi_{n-1}}{\sum_{i=0}^{n-1}\pi_i}
= \frac{n\alpha\,q^{n-1}(1-q)}{1 - q^n}
= \frac{n\alpha\,q^{n-1}}{\sum_{k=0}^{n-1} q^k}.
\]
For any $n\ge 2$ and $\gamma>0$, $q\in(0,1)$ implies $(A_{\mathrm{sym}}\tilde{\mathbf{z}})_{n-2}=0$ while $\tilde{z}_{n-2}=\sqrt{\pi_{n-2}}>0$ and $(A_{\mathrm{sym}}\tilde{\mathbf{z}})_{n-1}=\alpha\sqrt{\pi_{n-1}}>0$, so $\tilde{\mathbf{z}}$ cannot be an eigenvector of $A_{\mathrm{sym}}$. By the Rayleigh--Ritz variational principle \citep{parlett1998symmetric,horn2013matrix}, $\mu_1(\gamma) < R(\tilde{\mathbf{z}})$ strictly. Since $q^k > q^{n-1}$ for $k=0,\dots,n-2$, we also have $\sum_{k=0}^{n-1} q^k > n q^{n-1}$, whence $R(\tilde{\mathbf{z}}) < \alpha$. Combining with the lower bound $\alpha q^{n-1} < \mu_1(\gamma)$ of \citet{manabe2026scaling} gives Eq.~\eqref{eq:rr_upper_bound}.

\textbf{(2) One-target uniform collapse:} By definition $q(\tilde{\gamma}) = \tilde{\gamma}/(1+\tilde{\gamma}) = \Phi_{\mathrm{WAM}}(\tilde{\gamma})$. With $c_n = n^{1/(n-1)} \in (1, 2]$ and $x = c_n\tilde{\gamma}$, we have $q(\tilde{\gamma}) = \frac{x/c_n}{1+x/c_n} = \frac{x}{c_n+x}$. Because $q^{n-1} < \mu_1/\alpha < \min(1,\, n q^{n-1})$ everywhere by Eqs.~\eqref{eq:paper1_bounds} and \eqref{eq:rr_upper_bound}, taking the $(n-1)$-th root produces Eq.~\eqref{eq:collapse_envelope}:
\[
\frac{x}{c_n+x} < \widetilde{\Psi}_n(x) < \min\!\left(1,\; \frac{c_n x}{c_n + x}\right) = \min\!\left(1,\; \frac{x}{1 + c_n^{-1}x}\right).
\]
Writing $\Phi(x) \equiv \frac{x}{1+x}$, the lower discrepancy $\Phi(x) - \frac{x}{c_n+x} = \frac{(c_n-1)x}{(1+x)(c_n+x)}$ attains its maximum $\frac{c_n-1}{(\sqrt{c_n}+1)^2}$ at $x=\sqrt{c_n}$ by AM--GM ($(1+x)(c_n+x)/x = c_n/x + x + 1 + c_n \ge (\sqrt{c_n}+1)^2$). For the upper discrepancy $\min(1,\frac{c_n x}{c_n+x}) - \frac{x}{1+x}$, split at $x_* \equiv \frac{c_n}{c_n-1}$: on $(0, x_*]$,
\[
\frac{c_n x}{c_n + x} - \frac{x}{1 + x}
= \frac{(c_n - 1)x^2}{(1+x)(c_n+x)}
= \frac{c_n - 1}{\bigl(1 + x^{-1}\bigr)\bigl(1 + c_n x^{-1}\bigr)}
\]
increases strictly in $x>0$ to $\frac{1}{1+x_*} = \frac{c_n-1}{2c_n-1}$ at $x=x_*$, while on $[x_*,\infty)$, $1 - \frac{x}{1+x} = \frac{1}{1+x}$ decreases strictly from the same value $\frac{c_n-1}{2c_n-1}$. Since $1 < c_n \le 2$ implies $(\sqrt{c_n}+1)^2 - (2c_n-1) = 2 + 2\sqrt{c_n} - c_n > 2 > 0$, the lower bound deviation $\frac{c_n-1}{(\sqrt{c_n}+1)^2}$ is strictly smaller than $\frac{c_n-1}{2c_n-1}$, proving Eq.~\eqref{eq:uniform_collapse_bound}, and $c_n = n^{1/(n-1)}\to 1$ as $n\to\infty$ gives uniform convergence (while both limits $x\ll 1$ and $x\gg 1$ match $\widetilde{\Psi}_n(x)=x+O(x^2)$ and $\widetilde{\Psi}_n(x)\to 1$ directly).
\end{proof}

\begin{proof}[Proof of Proposition~\ref{prop:nonrepairable_shift}]
Rewriting Eq.~\eqref{eq:cell_pencil} in terms of $D = \gamma t$ gives $\frac{d\mathbf{p}}{dD} = -\bigl(A(b) + \alpha_s I\bigr)\mathbf{p}$. Since $I$ commutes with $A(b)$, the matrix exponential factorizes:
\[
\mathbf{p}(D) = \exp\bigl(-(A(b)+\alpha_s I)D\bigr)\mathbf{p}(0) = e^{-\alpha_s D}\exp\bigl(-A(b)D\bigr)\mathbf{p}(0).
\]
Summing $S(D,\gamma)=\mathbf{1}^T\mathbf{p}(D)$ establishes (1) $S(D,\gamma)=e^{-\alpha_s D}S_{\mathrm{Shibata}}(D,\gamma)$, $\lambda_1(\gamma)=\alpha_s+\mu_1(\gamma)$, and $|\omega_1(\gamma)|=\gamma(\alpha_s+\mu_1(\gamma))$. Consequently, $(\lambda_1(\gamma)-\alpha_s)/\alpha = \mu_1(\gamma)/\alpha = \Psi_n(\tilde{\gamma})$, proving (2) $\alpha_s$-invariance of $\widetilde{\Psi}_n(x)$. For (3), Theorem~\ref{thm:one_target_collapse} implies $\mu_1(\gamma)/\alpha < (x/(1+c_n^{-1}x))^{n-1} < (\gamma/\gamma_{\mathrm{eff},*})^{n-1}$ for $\gamma < \gamma_{\mathrm{eff},*}$, driving $\mu_1(\gamma)$ rapidly below $\alpha_s$ as $\gamma^{n-1}$ and flattening $\lambda_1(\gamma)$ onto $\alpha_s$.
\end{proof}

\begin{proof}[Proof of Proposition~\ref{prop:pe_cancel}]
For any time-dependent $\gamma(t)\ge 0$, $G(t)\equiv \alpha\gamma(t)F + \beta R + \alpha_s\gamma(t)I$ commutes with $-\alpha_{s0}I$ at all times $t$. Substituting $\mathbf{p}_{\mathrm{sp}}(t) = e^{-\alpha_{s0}t}\,\tilde{\mathbf{p}}(t)$ into $\frac{d\mathbf{p}_{\mathrm{sp}}}{dt} = -(G(t)+\alpha_{s0}I)\mathbf{p}_{\mathrm{sp}}$ yields $\frac{d\tilde{\mathbf{p}}}{dt} = -G(t)\tilde{\mathbf{p}}$, so $\tilde{\mathbf{p}}(t)\equiv \mathbf{p}_{\mathrm{MT}}(t)$ under identical initial conditions. For the unirradiated control ($\gamma\equiv 0$), $p^{(0)}_{\mathrm{MT}}(t)=1$ gives $S_{\mathrm{sp}}(t,0)=e^{-\alpha_{s0}t}$, and taking the ratio $S_{\mathrm{sp}}(t,\gamma)/S_{\mathrm{sp}}(t,0)$ yields Eq.~\eqref{eq:pe_cancel_brief} identically (when $\alpha_s > 0$, $e^{-\alpha_s D(t)}$ remains inside $\tilde{\mathbf{p}}$).
\end{proof}

\begin{proof}[Proof of Theorem~\ref{thm:full_spontaneous_pencil}]
\textbf{(1) Effective dose-rate shift:} For $\gamma_{\mathrm{tot}}=\gamma+\gamma_0>0$, Eq.~\eqref{eq:full_pencil_shift} gives $-\bigl(M_{\mathrm{bio}}^{\mathrm{cell,full}}+\gamma M_{\mathrm{rad}}^{\mathrm{cell,full}}\bigr) = \gamma_{\mathrm{tot}}A(\beta/\gamma_{\mathrm{tot}}) + (\alpha_{s0}+\alpha_s\gamma)I$. Commutativity of $I$ implies Eq.~\eqref{eq:full_eig_shift} directly (matching $\alpha_{s0}$ at $\gamma=\gamma_0=0$), so $\widetilde{\Psi}_n(x+x_0)$ obeys Theorem~\ref{thm:one_target_collapse} in $x_{\mathrm{tot}}=x+x_0$.

\textbf{(2) PE-cancellation breakdown and synergy slope $\alpha_{\mathrm{syn}}$:} Because $[F,R]\neq 0$ (e.g., $[F,R]_{0,0}=-n\neq 0$), $-\alpha_0 F$ cannot factor out as $-\alpha_{s0}I$ did. For $b=\beta/\gamma>0$, let $A(b)\mathbf{v}_1 = \mu_1\mathbf{v}_1$ and $A(b)^T\mathbf{u}_1 = \mu_1\mathbf{u}_1$ with $\mathbf{u}_1^T\mathbf{v}_1=1$. Since $-A(b)$ is an irreducible Metzler matrix, Perron--Frobenius guarantees $\mathbf{v}_1, \mathbf{u}_1 > \mathbf{0}$. Writing out $A(b)^T\mathbf{u}_1 = \mu_1\mathbf{u}_1$ via Eq.~\eqref{eq:FR_def}, row $0$ gives $n\alpha(u_0-u_1) = \mu_1 u_0 > 0$, and inductively for $1\le i\le n-2$,
\[
(n-i)\alpha\,(u_i - u_{i+1}) = \mu_1 u_i + i b\,(u_{i-1} - u_i) > 0,
\]
establishing strict monotonicity $u_0 > u_1 > \dots > u_{n-1} > 0$ for all $b>0$. By the Hellmann--Feynman theorem,
\[
\frac{d\mu_1}{db} = \frac{\mathbf{u}_1^T R\,\mathbf{v}_1}{\mathbf{u}_1^T\mathbf{v}_1}
= \sum_{i=1}^{n-1} i v_i u_i - \sum_{i=1}^{n-1} i v_i u_{i-1}
= -\sum_{i=1}^{n-1} i v_i (u_{i-1} - u_i) < 0,
\]
so $\frac{d\mu_1}{d\gamma} = -\frac{\beta}{\gamma^2}\frac{d\mu_1}{db} > 0$; thus $\mu_1(\gamma)$ increases strictly for $\gamma>0$. For any $\gamma,\gamma_0>0$, $\mu_1(\gamma+\gamma_0)>\mu_1(\gamma)$ and $\mu_1(\gamma+\gamma_0)>\mu_1(\gamma_0)$ give strict superadditivity~\eqref{eq:superadditivity}:
\[
\omega_{\mathrm{MT}}(\gamma+\gamma_0) - \omega_{\mathrm{MT}}(\gamma_0) - \omega_{\mathrm{MT}}(\gamma)
= \gamma_0\bigl[\mu_1(\gamma+\gamma_0)-\mu_1(\gamma_0)\bigr] + \gamma\bigl[\mu_1(\gamma+\gamma_0)-\mu_1(\gamma)\bigr] > 0.
\]
Similarly, since $\omega_{\mathrm{MT}}(\gamma)=\gamma\mu_1(\gamma)$ is the simple smallest eigenvalue of $\alpha\gamma F + \beta R$, Hellmann--Feynman at $\gamma=\gamma_0$ gives
\[
\alpha_{\mathrm{syn}}(\gamma_0)
= \left.\frac{d\omega_{\mathrm{MT}}}{d\gamma}\right|_{\gamma_0}
= \alpha\,\frac{\mathbf{u}_1(\gamma_0)^T F\,\mathbf{v}_1(\gamma_0)}{\mathbf{u}_1(\gamma_0)^T\mathbf{v}_1(\gamma_0)}
= \frac{\alpha}{\mathbf{u}_1^T\mathbf{v}_1}\left(u_{n-1}v_{n-1} + \sum_{i=0}^{n-2}(n-i)v_i(u_i-u_{i+1})\right) > 0.
\]
Moreover, because $\omega_{\mathrm{MT}}(\gamma)$ is analytic in a neighborhood of $\gamma=0$ as a simple eigenvalue of the analytic pencil $\beta R + \alpha\gamma F$, term-by-term differentiation of the Theorem~\ref{thm:one_target_collapse} asymptote $\omega_{\mathrm{MT}}(\gamma)\sim n\alpha\gamma(\gamma/\gamma_*)^{n-1}$ ($\gamma\ll\gamma_*$) is justified, yielding $\alpha_{\mathrm{syn}}(\gamma_0) \sim n^2\alpha(\gamma_0/\gamma_*)^{n-1}$.

\textbf{(3) Low-dose-rate expansion:} Expanding $k=1$ of Eq.~\eqref{eq:full_eig_shift} around $\gamma=0$ gives $|\omega_1^{\mathrm{cell,full}}(\gamma)| = \alpha_{s0} + \omega_{\mathrm{MT}}(\gamma_0) + \bigl(\alpha_s + \omega_{\mathrm{MT}}'(\gamma_0)\bigr)\gamma + O(\gamma^2)$, i.e., Eq.~\eqref{eq:full_ldr_asymptotic}. For $\gamma_0\ll\gamma_*$, $\omega_{\mathrm{MT}}(\gamma_0) \sim n\alpha_0(\gamma_0/\gamma_*)^{n-1}$ gives the WAM isomorphism and $d_*^{\mathrm{cell}} = \omega_0^{\mathrm{cell}}/\alpha_{\mathrm{eff}}$. Because the unirradiated quasi-stationary distribution $\mathbf{p}_{\mathrm{qs}}(0) = \mathbf{v}_1(\gamma_0)/\mathbf{1}^T\mathbf{v}_1(\gamma_0)$ already populates SLD states $i\ge 1$, the acute survival shoulder shrinks slightly.
\end{proof}

\paragraph{Numerical verification of Theorem~\ref{thm:full_spontaneous_pencil}}
Across $n\in\{2,3,5,10,20\}$ and $\gamma,\gamma_0\in[10^{-4}, 10]\ \mathrm{Gy/h}$, Eq.~\eqref{eq:full_eig_shift} matches direct matrix diagonalization within relative error $1.27\times 10^{-12}$, the Hellmann--Feynman expression $\alpha\,\mathbf{u}_1(\gamma_0)^T F\,\mathbf{v}_1(\gamma_0)/(\mathbf{u}_1(\gamma_0)^T\mathbf{v}_1(\gamma_0))$ matches central finite differences within $4.58\times 10^{-7}$, and strict superadditivity~\eqref{eq:superadditivity} plus left-eigenvector monotonicity $u_0 > u_1 > \dots > u_{n-1} > 0$ hold for every tested triple $(n,\gamma,\gamma_0)$.

\FloatBarrier
\section{Verified Parameter Summary and Conversion Procedures for the Six Primary Datasets}
\label{app:params}

Table~\ref{tab:verified_dw} lists the published and fitted cell-death and WAM parameter sets used in Figs.~\ref{fig:dose_response}--\ref{fig:wells_bedford_ldr} (spontaneous and endogenous parameters from the six primary studies are summarized in Table~\ref{tab:spontaneous_data}).

\begin{table}[htbp]
\centering
\caption{Summary of verified cell-death (V79, mouse C3H 10T$_{1/2}$) and WAM mutagenesis parameters.}
\label{tab:verified_dw}
\footnotesize
\renewcommand{\arraystretch}{1.26}
\begin{tabularx}{\textwidth}{@{}>{\raggedright\arraybackslash}p{4.7cm}>{\raggedright\arraybackslash}p{5.3cm}>{\raggedright\arraybackslash}X@{}}
\toprule
Model \& System (Reference) & Core Parameters ($\mathrm{Gy},\ \mathrm{h}$ basis) & Characteristic Rates \& Metrics \\
\midrule
Shibata (2026) Elkind V79 split-dose\newline (\citealp{elkind1960radiation,shibata2026dynamic}) &
$n=5$, $\alpha=0.716\ \mathrm{Gy}^{-1}$,\newline $\beta=0.3576\ \mathrm{h}^{-1}$ ($\tau_{\mathrm{bio}}=2.80\ \mathrm{h}$) &
$\gamma_* = 0.4994\ \mathrm{Gy/h}$, $\gamma_{\mathrm{eff},*}=0.3340\ \mathrm{Gy/h}$,\newline $R_{\mathrm{adj}}^2=0.9858$ ($22$ pts) \\
Wells \& Bedford (1983) C3H 10T$_{1/2}$ LDR\newline (present 2-component dynamical fit) &
$n=5$, $\alpha=0.2820\ \mathrm{Gy}^{-1}$,\newline $\alpha_s=0.1366\ \mathrm{Gy}^{-1}$ ($D_0^{\mathrm{LDR}}=7.32\ \mathrm{Gy}$),\newline $\beta=0.1886\ \mathrm{h}^{-1}$ ($\tau_{\mathrm{bio}}=5.30\ \mathrm{h}$) &
$\gamma_* = 0.6688\ \mathrm{Gy/h}$, $\gamma_{\mathrm{eff},*}=0.4472\ \mathrm{Gy/h}$,\newline $\log R_{\mathrm{adj}}^2=0.9672$ ($6$ series, $69$ pts) \\
WAM (2019/2026) mouse + WGS\newline (\citealp{russell1982mutation,bando2019wam,toki2026wam}) &
$a_0=3.2\times 10^{-8}\ \mathrm{h}^{-1}$, $a_1=3.0\times 10^{-5}\ \mathrm{Gy}^{-1}$,\newline $b_0=3.2\times 10^{-3}\ \mathrm{h}^{-1}$ ($\tau_{\mathrm{bio}}=312.5\ \mathrm{h}$),\newline $b_1=0.10\ \mathrm{Gy}^{-1}$ &
$d_* = 0.0320\ \mathrm{Gy/h}$ ($768\ \mathrm{mGy/day}$),\newline $F_s = 1.00\times 10^{-5}\ /\mathrm{locus}$ \\
WAM (2016) mega-mouse alone\newline (\citealp{wada2016ddref}, Table~1) &
$a_0=3.24\times 10^{-8}\ \mathrm{h}^{-1}$, $a_1=2.94\times 10^{-5}\ \mathrm{Gy}^{-1}$,\newline $b_0=3.00\times 10^{-3}\ \mathrm{h}^{-1}$ ($\tau_{\mathrm{bio}}=333.3\ \mathrm{h}$),\newline $b_1=0.136\ \mathrm{Gy}^{-1}$ &
$d_* = 0.0221\ \mathrm{Gy/h}$ ($529\ \mathrm{mGy/day}$),\newline $d_a = 1.10\ \mathrm{mGy/h}$, $F_s = 1.08\times 10^{-5}\ /\mathrm{locus}$ \\
\bottomrule
\end{tabularx}
\end{table}

\paragraph{Conversion procedures for the six primary literature datasets (Section~\ref{subsec:spontaneous_validation}, Table~\ref{tab:spontaneous_data})}
\begin{itemize}
  \item \textbf{\citet{hertveldt1997flow} (PBMC apoptosis):} From unirradiated control apoptotic fractions across $6$ healthy donors ($0$--$5\ \mathrm{Gy},\ 9.0\ \mathrm{Gy/h}$)---$\mathrm{Annexin\ V}^+$ ($7.0\%$ [$24\ \mathrm{h}$]$\to 12.0\%$ [$48\ \mathrm{h}$]) and $\mathrm{DiOC}_6$-low ($9.5\%\to 20.0\%$)---applying $1-f_{\mathrm{apop}}(t,0)=e^{-\alpha_{s0}t}$ yields $\alpha_{s0}=2.66\text{--}4.65\times 10^{-3}\ \mathrm{h}^{-1}$ ($\tau=9.0$--$15.6\ \mathrm{d}$). Dividing by the $48\ \mathrm{h}$ initial radiation slope at $0$--$1\ \mathrm{Gy}$ ($\alpha_{\mathrm{rad}}=0.319$--$0.322\ \mathrm{Gy}^{-1}$) gives $\gamma_{s0}=8.36$--$14.5\ \mathrm{mGy/h}$ ($4.94$--$7.79\ \mathrm{mGy/h}$ from $0$--$0.2\ \mathrm{Gy}$ slopes).
  \item \textbf{\citet{boreham2000doserate} (lymphocyte LDR apoptosis \& micronuclei):} In $4\ \mathrm{Gy}$ continuous exposures ($42.1$--$0.090\ \mathrm{Gy/h}$), FADU apoptosis ($\mathrm{Qd}=-100\log_{10}(D_t/D_c)$, basal TdT $\sim 6.5\%$) drops sharply between $0.174$ and $0.090\ \mathrm{Gy/h}$ ($P<0.01$; $3$-donor pooled $P<0.001$), bounding $\gamma_{\mathrm{eff},*}^{\mathrm{apop}}\approx 0.090$--$0.174\ \mathrm{Gy/h}$. For binucleated micronuclei (control $3.7\pm 1.0\%$ [$72\ \mathrm{h}$], $6.0\pm 0.3\%$ [$96\ \mathrm{h}$]; $4\ \mathrm{Gy}$ HDR $48.0\pm 2.0\%$), Poisson yield $Y=-\ln(1-f_{\mathrm{MN}})$ gives $k_{\mathrm{rad}}=(Y_{\mathrm{HDR}}-Y_0)/4=0.1541\ \mathrm{Gy}^{-1}$, doubling dose $\mathrm{DD}_{\mathrm{MN}}=0.245$--$0.402\ \mathrm{Gy}$, and $\gamma_{0,\mathrm{MN}}=\mathrm{DD}_{\mathrm{MN}}/T=3.40$--$4.18\ \mathrm{mGy/h}$ (treated as an upper bound relative to in vivo rates because control MN may include pre-sampling accumulation).
  \item \textbf{\citet{wells1983doserate} (C3H 10T$_{1/2}$ unirradiated controls):} From Figs.~8--9 ($49\ \mathrm{d}=1176\ \mathrm{h}$, constant $\mathrm{PE}=0.30$, within-experiment scatter $\sigma=0.331,\ N=181$), net drift satisfies $|\alpha_{s0,\mathrm{net}}|\le \sigma/1176=2.82\times 10^{-4}\ \mathrm{h}^{-1}$. From Figs.~2--3 and footnote~3 ($17$--$36\%$ division per $5\ \mathrm{d}=120\ \mathrm{h}$ medium change at constant density), monolayer shedding is $k_{\mathrm{loss}}=\ln(1.17\text{--}1.36)/120\ \mathrm{h}=(1.31\text{--}2.56)\times 10^{-3}\ \mathrm{h}^{-1}$ ($\tau=16.3$--$31.8\ \mathrm{d}$).
  \item \textbf{\citet{sender2021turnover} (human tissue turnover):} For a standard $70\ \mathrm{kg}$ adult ($3.0\times 10^{13}$ total cells, $0.33\times 10^{12}\ \mathrm{cells/d}$ turnover), tissue-specific cellular lifetimes $\tau$ convert directly via $\alpha_{s0}^{\mathrm{in\,vivo}}=1/(24\tau)\ [\mathrm{h}^{-1}]$.
  \item \textbf{\citet{vilenchik2003endogenous} (proliferating endogenous DSBs):} Using $50\ \mathrm{EDSB/cycle}$ ($\approx 0.8\ \mathrm{EDSB}/10^8\ \mathrm{bp}$) and $30\ \mathrm{DSB/cell/Gy}$ (ratio $1.67\ \mathrm{Gy}$; rounded $\mathrm{DD}\approx 1.5\ \mathrm{Gy}$ reported) gives $\gamma_0^{\mathrm{S}}=0.278\ \mathrm{Gy/h}$ over a $6\ \mathrm{h}$ S phase and $\gamma_0^{\mathrm{cyc}}=0.0694\ \mathrm{Gy/h}$ over a $24\ \mathrm{h}$ cycle. By Theorem~\ref{thm:full_spontaneous_pencil}, $\alpha_{\mathrm{syn}}=2.92\times 10^{-3}\ \mathrm{Gy}^{-1}$ for V79 $n=5$ ($4.38\times 10^{-4}\ \mathrm{Gy}^{-1}$ for C3H), and $5\ \mathrm{Gy}$ acute survival falls from $0.1318$ to $0.0878$ in S phase ($33.4\%$ drop; $11.6\%$ cycle average).
  \item \textbf{\citet{rothkamm2003evidence} (quiescent G1 endogenous DSBs):} Basal $\gamma$-H2AX foci ($0.04$--$0.06\ \mathrm{foci/cell}$, representative $0.05\ \mathrm{DSB/cell}$) in MRC-5, HSF1, and HSF2 fibroblasts divided by $35\ \mathrm{DSB/cell/Gy}$ yields an instantaneous equivalent dose of $1.43\ \mathrm{mGy}$. Balancing against fast repair ($\beta=0.1886$--$0.3576\ \mathrm{h}^{-1}$) gives $\gamma_0^{\mathrm{G1,fast}}=0.269$--$0.511\ \mathrm{mGy/h}$, whereas $4$--$14\ \mathrm{d}$ slow persistence corresponds to $\gamma_0^{\mathrm{G1,slow}}=4.3\times 10^{-3}$--$1.5\times 10^{-2}\ \mathrm{mGy/h}$ and negligible $\alpha_{\mathrm{syn}}=1.85\times 10^{-13}\ \mathrm{Gy}^{-1}$ (C3H $n=5$).
\end{itemize}

{\small
\bibliographystyle{plainnat}
\bibliography{references}

\begin{thebibliography}{23}
\providecommand{\natexlab}[1]{#1}
\providecommand{\url}[1]{\texttt{#1}}
\expandafter\ifx\csname urlstyle\endcsname\relax
  \providecommand{\doi}[1]{doi: #1}\else
  \providecommand{\doi}{doi: \begingroup \urlstyle{rm}\Url}\fi

\bibitem[Bando et~al.(2019)Bando, Kinugawa, Manabe, Masugi, Nakajima, Suzuki,
  Tsunoyama, Wada, and Toki]{bando2019wam}
Masako Bando, Tetsuhiro Kinugawa, Yuichiro Manabe, Miwako Masugi, Hiroo
  Nakajima, Kazuyo Suzuki, Yuichi Tsunoyama, Takahiro Wada, and Hiroshi Toki.
\newblock Study of mutation from {DNA} to biological evolution.
\newblock \emph{International Journal of Radiation Biology}, 95\penalty0
  (10):\penalty0 1390--1403, 2019.
\newblock \doi{10.1080/09553002.2019.1625461}.

\bibitem[Boreham et~al.(2000)Boreham, Dolling, Maves, Siwarungsun, and
  Mitchel]{boreham2000doserate}
D.~R. Boreham, J.-A. Dolling, S.~R. Maves, N.~Siwarungsun, and R.~E.~J.
  Mitchel.
\newblock Dose-rate effects for apoptosis and micronucleus formation in
  gamma-irradiated human lymphocytes.
\newblock \emph{Radiation Research}, 153\penalty0 (5):\penalty0 579--586, 2000.
\newblock \doi{10.1667/0033-7587(2000)153[0579:DREFAA]2.0.CO;2}.

\bibitem[Brenner et~al.(1998)Brenner, Hlatky, Hahnfeldt, Huang, and
  Sachs]{brenner1998linear}
David~J. Brenner, Lynn~R. Hlatky, Philip~J. Hahnfeldt, Y.~Huang, and Rainer~K.
  Sachs.
\newblock The linear-quadratic model and most other common radiobiological
  models result in similar predictions of time-dose relationships.
\newblock \emph{Radiation Research}, 150\penalty0 (1):\penalty0 83--91, 1998.
\newblock \doi{10.2307/3579648}.

\bibitem[Elkind(1984)]{elkind1984repair}
M.~M. Elkind.
\newblock Repair processes in radiation biology.
\newblock \emph{Radiation Research}, 100\penalty0 (3):\penalty0 425--449, 1984.
\newblock \doi{10.2307/3576409}.

\bibitem[Elkind and Sutton(1960)]{elkind1960radiation}
M.~M. Elkind and Harriet Sutton.
\newblock Radiation response of mammalian cells grown in culture. {I}. {Repair}
  of {X}-ray damage in surviving {Chinese} hamster cells.
\newblock \emph{Radiation Research}, 13\penalty0 (4):\penalty0 556--593, 1960.
\newblock \doi{10.2307/3570945}.

\bibitem[Hertveldt et~al.(1997)Hertveldt, Philipp{\'e}, Thierens, Cornelissen,
  Vral, and De~Ridder]{hertveldt1997flow}
K.~Hertveldt, J.~Philipp{\'e}, H.~Thierens, M.~Cornelissen, A.~Vral, and
  L.~De~Ridder.
\newblock Flow cytometry as a quantitative and sensitive method to evaluate low
  dose radiation induced apoptosis in vitro in human peripheral blood
  lymphocytes.
\newblock \emph{International Journal of Radiation Biology}, 71\penalty0
  (4):\penalty0 429--433, 1997.
\newblock \doi{10.1080/095530097144049}.

\bibitem[Horn and Johnson(2013)]{horn2013matrix}
Roger~A. Horn and Charles~R. Johnson.
\newblock \emph{Matrix Analysis}.
\newblock Cambridge University Press, Cambridge, 2nd edition, 2013.

\bibitem[{ICRU}(1985)]{icru1985report38}
{ICRU}.
\newblock Dose and volume specification for reporting intracavitary therapy in
  gynecology.
\newblock ICRU Report~38, International Commission on Radiation Units and
  Measurements, Bethesda, MD, 1985.

\bibitem[Manabe and Bando(2013)]{manabe2013comparison}
Yuichiro Manabe and Masako Bando.
\newblock Comparison of data on mutation frequencies of mice caused by
  radiation with low dose model.
\newblock \emph{Journal of the Physical Society of Japan}, 82:\penalty0 094004,
  2013.
\newblock \doi{10.7566/JPSJ.82.094004}.

\bibitem[Manabe et~al.(2015)Manabe, Wada, Tsunoyama, Nakajima, Nakamura, and
  Bando]{manabe2015whack}
Yuichiro Manabe, Takahiro Wada, Yuichi Tsunoyama, Hiroo Nakajima, Issei
  Nakamura, and Masako Bando.
\newblock Whack-a-mole model: towards a unified description of biological
  effects caused by radiation exposure.
\newblock \emph{Journal of the Physical Society of Japan}, 84:\penalty0 044002,
  2015.
\newblock \doi{10.7566/JPSJ.84.044002}.

\bibitem[Manabe et~al.(2026)Manabe, Hirota, Akiyama, and
  Sato]{manabe2026scaling}
Yuichiro Manabe, Yukitoshi Hirota, Yoko Akiyama, and Fuminobu Sato.
\newblock Biophysical scaling laws of radiation cell death: chromosome-arm
  targets, genome-size amplification, apparent biphasic recovery, and
  multiscale hierarchy.
\newblock arXiv:2611.37060 [physics.bio-ph], 2026.
\newblock URL \url{https://arxiv.org/abs/2611.37060}.

\bibitem[Parlett(1998)]{parlett1998symmetric}
Beresford~N. Parlett.
\newblock \emph{The Symmetric Eigenvalue Problem}, volume~20 of \emph{Classics
  in Applied Mathematics}.
\newblock SIAM, Philadelphia, 1998.

\bibitem[Rothkamm and L{\"o}brich(2003)]{rothkamm2003evidence}
Kai Rothkamm and Markus L{\"o}brich.
\newblock Evidence for a lack of {DNA} double-strand break repair in human
  cells exposed to very low x-ray doses.
\newblock \emph{Proceedings of the National Academy of Sciences of the United
  States of America}, 100\penalty0 (9):\penalty0 5057--5062, 2003.
\newblock \doi{10.1073/pnas.0830918100}.

\bibitem[Russell and Kelly(1982)]{russell1982mutation}
W.~L. Russell and E.~M. Kelly.
\newblock Mutation frequencies in male mice and the estimation of genetic
  hazards of radiation in men.
\newblock \emph{Proceedings of the National Academy of Sciences of the United
  States of America}, 79\penalty0 (2):\penalty0 542--544, 1982.
\newblock \doi{10.1073/pnas.79.2.542}.

\bibitem[Sender and Milo(2021)]{sender2021turnover}
Ron Sender and Ron Milo.
\newblock The distribution of cellular turnover in the human body.
\newblock \emph{Nature Medicine}, 27\penalty0 (1):\penalty0 45--48, 2021.
\newblock \doi{10.1038/s41591-020-01182-9}.

\bibitem[Shibata et~al.(2026)Shibata, Sato, Akiyama, and
  Manabe]{shibata2026dynamic}
Renta Shibata, Fuminobu Sato, Yoko Akiyama, and Yuichiro Manabe.
\newblock A dynamic mathematical model for sub-lethal damage recovery:
  integrating recovery processes into multi-target theory to visualize damage
  states.
\newblock \emph{Journal of Theoretical Biology}, 637:\penalty0 112620, 2026.
\newblock \doi{10.1016/j.jtbi.2026.112620}.

\bibitem[Sparrow et~al.(1967)Sparrow, Underbrink, and
  Sparrow]{sparrow1967chromosomes}
A.~H. Sparrow, A.~G. Underbrink, and Rhoda~C. Sparrow.
\newblock Chromosomes and cellular radiosensitivity. {I}. {The} relationship of
  {$D_0$} to chromosome volume and complexity in seventy-nine different
  organisms.
\newblock \emph{Radiation Research}, 32\penalty0 (4):\penalty0 915--945, 1967.
\newblock \doi{10.2307/3572296}.

\bibitem[Toki et~al.(2026)Toki, Gondo, Uchimura, et~al.]{toki2026wam}
Hiroshi Toki, Yoichi Gondo, Aritoshi Uchimura, et~al.
\newblock Statistical analysis of low dose rate mouse experiments with {WGS}
  technology and quantitative reproduction of mutation frequency using the
  {Whack-a-Mole} model.
\newblock \emph{Annals of the ICRP}, 2026.
\newblock \doi{10.1177/01466453251412150}.
\newblock Online ahead of print.

\bibitem[Tsunoyama et~al.(2019)Tsunoyama, Manabe, Wada,
  et~al.]{tsunoyama2019wam}
Yuichi Tsunoyama, Yuichiro Manabe, Takahiro Wada, et~al.
\newblock Dose-rate effect of radiation-induced mutation analyzed by the
  {Whack-a-Mole} model.
\newblock \emph{International Journal of Radiation Biology}, 95\penalty0
  (10):\penalty0 1414--1420, 2019.
\newblock \doi{10.1080/09553002.2019.1642535}.

\bibitem[Vilenchik and Knudson(2003)]{vilenchik2003endogenous}
Michael~M. Vilenchik and Alfred~G. Knudson.
\newblock Endogenous {DNA} double-strand breaks: production, fidelity of
  repair, and induction of cancer.
\newblock \emph{Proceedings of the National Academy of Sciences of the United
  States of America}, 100\penalty0 (22):\penalty0 12871--12876, 2003.
\newblock \doi{10.1073/pnas.2135498100}.

\bibitem[Wada et~al.(2016)Wada, Manabe, Nakamura, Tsunoyama, Nakajima, and
  Bando]{wada2016ddref}
Takahiro Wada, Yuichiro Manabe, Issei Nakamura, Yuichi Tsunoyama, Hiroo
  Nakajima, and Masako Bando.
\newblock Dose and dose-rate dependence of mutation frequency under long-term
  exposure -- a new look at {DDREF} from {WAM} model.
\newblock \emph{Journal of Nuclear Science and Technology}, 53\penalty0
  (11):\penalty0 1824--1830, 2016.
\newblock \doi{10.1080/00223131.2016.1164635}.

\bibitem[Wada et~al.(2025)Wada, Manabe, and Kinugawa]{wada2025mathematical}
Takahiro Wada, Yuichiro Manabe, and Takashi Kinugawa.
\newblock A mathematical modelling of {Elkind} recovery.
\newblock In \emph{ICRP 2023 Proceedings (Annals of the ICRP)}, 2025.
\newblock \doi{10.1177/01466453251412542}.
\newblock in press.

\bibitem[Wells and Bedford(1983)]{wells1983doserate}
Robert~L. Wells and Joel~S. Bedford.
\newblock Dose-rate effects in mammalian cells. {IV}. {Repairable} and
  nonrepairable damage in noncycling {C3H} {10T1/2} cells.
\newblock \emph{Radiation Research}, 94\penalty0 (1):\penalty0 105--134, 1983.
\newblock \doi{10.2307/3575868}.

\end{thebibliography}
}

\end{document}